\documentclass[fleqn,usenatbib]{mnras}

\usepackage{newtxtext,newtxmath}

\usepackage[T1]{fontenc}

\DeclareRobustCommand{\VAN}[3]{#2}
\let\VANthebibliography\thebibliography
\def\thebibliography{\DeclareRobustCommand{\VAN}[3]{##3}\VANthebibliography}

\usepackage{graphicx}	
\usepackage{amsmath}	

\usepackage[dvipsnames]{xcolor}
\usepackage{float}
\restylefloat{table}
\usepackage{caption}
\usepackage{subfig}
\usepackage{subcaption}
\usepackage{listings}
\usepackage{enumerate}

\usepackage[utf8]{inputenc}
\usepackage{geometry}
\usepackage{gensymb}
\usepackage{setspace}
\usepackage{fancyhdr}
\usepackage{natbib}
\usepackage[toc,page]{appendix} 
\usepackage{hyperref}
\usepackage{float}

\usepackage{booktabs,threeparttable}
\usepackage{array} 
\newcolumntype{C}[1]{>{\centering\arraybackslash}p{#1}} 
\usepackage{orcidlink}

\title[Perseus: star-formation and variability]{Large-scale star-formation and variability in the Perseus region}

\author[E. G. Mustienes-Rando et al.]
{ \parbox{\textwidth}{E. G. Mustienes-Rando$^{1}$\thanks{E-mail: egmustienesrando@dundee.ac.uk}\thanks{Based on observations made with the JAST80 telescope at the Observatorio Astrofísico de Javalambre (OAJ), in Teruel, owned, managed and operated by the Centro de Estudios de Física del Cosmos de Aragón (CEFCA).}\orcidlink{0009-0004-2995-0621},
A. Sicilia-Aguilar$^{1}$\orcidlink{0000-0002-8421-0851},
P. S. Teixeira$^{1}$\orcidlink{0000-0002-3665-5784},
R. S. Kahar$^{1}$\orcidlink{0009-0001-0006-3701},
F. Hollauf$^{1}$\orcidlink{0000-0002-4521-6521},\\
F. J. Galindo-Guil$^{2,3}$\orcidlink{0000-0003-4776-9098},
J. S. Kim$^{4}$\orcidlink{0000-0001-6072-9344},
V. Roccatagliata$^{5,6}$\orcidlink{0000-0002-4650-594X},
M. Vioque$^{7}$\orcidlink{0000-0002-4147-3846},
I. Mendigut\'ia$^{8}$\orcidlink{0000-0002-0233-5328},\\
D. Froebrich$^{9}$\orcidlink{0000-0003-4734-3345},
A. Scholz$^{10}$\orcidlink{0000-0001-8993-5053} and 
\'A. K\'osp\'al$^{11}$\orcidlink{0000-0001-7157-6275}} \vspace{0.4cm}\
\\
\parbox{\textwidth}{$^{1}$ SUPA, School of Science and Engineering, University of Dundee, Nethergate DD1 4HN, Dundee, UK\\
$^{2}$ Centro de Estudios de Física del Cosmos de Aragón (CEFCA), Plaza San Juan 1, 44001 Teruel, Teruel, Spain.\\
$^{3}$ Fundaci\'on Galileo Galilei - INAF, Rambla Jos\'e Ana Fern\'andez P\'erez 7, 38712 Bre\~na Baja, Tenerife, Spain\\
$^{4}$Steward Observatory, University of Arizona, 933 N. Cherry Ave., Tucson, AZ 85721-0065, USA \\
$^{5}$ Alma Mater Studiorum, Universitá di Bologna, Dipartimento di Fisica e Astronomia (DIFA), Via Gobetti 93/2, 40129 Bologna, Italy \\
$^{6}$ INAF-Osservatorio Astrofisico di Arcetri, Largo E. Fermi 5, 50125 Firenze, Italy\\
$^{7}$ European Southern Observatory, Karl-Schwarzschild-Str. 2, 85748 Garching bei München, Germany\\
$^{8}$ Centro de Astrobiología (CAB), CSIC-INTA, Camino Bajo del Castillo s/n,
Villanueva de la Cañada, E-28692 Madrid, Spain\\
$^{9}$ Centre for Astrophysics and Planetary Science, School of Physics and
Astronomy, University of Kent, Canterbury CT2 7NH, UK\\
$^{10}$ SUPA, School of Physics and Astronomy, University of St Andrews, North
Haugh, St Andrews KY16 9SS, Scotland, UK\\
$^{11}$ Konkoly Observatory, HUN-REN Research Centre for Astronomy and Earth Sciences, MTA Centre of Excellence, Konkoly-Thege Mikl\'os \'ut 15-17, 1121 Budapest, Hungary\\
}}

\date{Accepted 2026 December 15. Received 2026 December 15; in original form 2026 September 18}

\pubyear{\the\year{}}

\begin{document}

\label{firstpage}
\pagerange{\pageref{firstpage}--\pageref{lastpage}}
\maketitle

\begin{abstract}

We present a study of the young Perseus clusters IC~348 and NGC~1333 using a combination of \textit{Gaia} DR3 data and variability to explore the structure and star-formation history of the region.
\textit{Gaia} data were used to characterise the kinematic substructure, revealing four distinct populations in Perseus rather than the traditional picture of two isolated clusters, including a spatially extended bridge population linking IC~348 and NGC~1333. We identify 211 new astrometric members associated with the four subclusters.
Variability data from the \textit{North-PHASE Legacy Survey} were used to identify objects not accessible via astrometry, revealing 80 new members in the region that were missed by previous studies and our \textit{Gaia} analysis. \textit{North-PHASE} also enables us to identify the variability causes, measuring rotational periods for 137 members and probable members. Of 41 photometric CTTS, accretion is revealed to be relatively stable in 12 of them, with these displaying strong rotational modulations.
We encounter clear differences between the disk properties of the various astrometric groups, with a significantly lower disk fraction for proper motion outlier YSOs, which could be due to dynamical interactions during the processes that led to the formation of these sources. Our work is a first look at combining \textit{North-PHASE} and \textit{Gaia} data, revealing the power of a mixed astrometry and variability approach in understanding the complexity of star-forming regions.

\end{abstract}




\section{Introduction}
\label{1_introduction}

The study of young stellar clusters is essential to our understanding of star formation and subsequent evolution, in turn underpinning the emergence of planets from protoplanetary disks \citep{Lada2006anemic, Kruijssen2020clusterplanets}. However, cluster surveys are often limited by the telescopes' field of view (FoV), focusing on central regions while under-representing the outskirts of the clusters and their role in the wider star-forming picture \citep{herbst2000variability, mendigutia2022gaia}. Widening the scope of such studies has thus led to uncovering detailed spatial structures \citep{kounkel2022dynamical}, including large filamentary structures \citep{roccatagliata20203d}, and significant disked populations far from the cluster centres \citep{mendigutia2022gaia}. As such, star formation in clusters is seemingly less straightforward than previously established, requiring complementary observational approaches tailored to each region \citep{preibisch2012carina, roccatagliata2018cham,pelayo2023star,sicilia2024north}.

Much of this has been made possible by the \textit{Gaia} mission \citep{GaiaDR12016, GaiaDR2HR2018, vallenari2023gaia}, which has proved invaluable in the study of star-formation at different distances within the Milky Way. The mission's precise all-sky astrometry has allowed for kinematic substructure to be uncovered within star-forming clusters, providing substantial evidence of a complex star-formation landscape \citep{lindegren2000astrometric, kounkel2019galaxy1, teixeira2020lupus, teixeira2021monocerosOB4, pavlidou2022star, kounkel2022dynamical, pelayo2023star}. In combination with infra-red surveys, star-forming regions' complex landscapes can be further probed by diagnosing protoplanetary disks \citep{pelayo2023star}, which can vary at intra-cluster scales depending on the local molecular cloud environment  \citep{fang2012pismis, sicilia2013australis}.

However, kinematics alone cannot provide a complete census of young stellar populations, particularly for embedded sources, objects with poor astrometry, or members ejected from their natal environments. The inherent variability of young stellar objects \citep[YSOs,][]{Joy1945TTauri} means that photometric variability can be used to complete the view of star formation in clusters \citep{Briceno2001Orion}. \textit{North-PHASE}, which stands for \textit{Periodicity, Hot-Spots, Accretion Stability and early Evolution in the Northern Hemisphere}, is a Legacy Survey at the Javalambre Observatory that aims to complete the picture of star formation with multi-wavelength multi-cadence photometry \citep{sicilia2024north}. Following six young clusters, including those in the Perseus cloud, \textit{North-PHASE} aims to unpack the relation between variability, periodicity and accretion in young stars and to map the star-disk connections to underpin the conditions of early planet formation.

The Perseus region is an ideal site for the study of stellar formation and evolution in the solar neighbourhood \citep{ortiz2018gould, doi2021two}. Among other dispersed populations, it contains the clusters IC~348 and NGC~1333, with distances of 320 pc \citep{muench2007ic348} and 293 pc \citep{ortiz2018gould}, and ages 2-6 Myr \citep{luhman2003census} and 1-3 Myr \citep{luhman2016BDs}, respectively. Recent studies have revealed that Perseus is far more structured than a simple two-cluster system. Beyond IC~348 and NGC~1333, several additional stellar groups and distributed populations have been identified \citep{pavlidou2021substructure, olivares2023cosmic}, while an age gradient and large-scale motions suggest a complex formation history across the cloud \citep{wang2022distributed}. 

Perseus is also notable for its rich low-mass population \citep{luhman2003census, scholz2013substellar}. Both IC~348 and NGC~1333 host planetary-mass objects that have recently been observed with JWST \citep{luhman2023jwst, langeveld2024jwst}, reinforcing the importance of the region for studies of the low-mass end of the initial mass function \citep{salpeter1955luminosity}.

The region's proximity and active star-formation have led to both clusters being extensively studied separately, but it has only been in recent years that a more holistic approach to the region has been applied \citep{pavlidou2021substructure, wang2022distributed, olivares2023cosmic}. Five smaller associations beyond the two clusters were identified in \citet{pavlidou2021substructure}, with additional interstitial populations defined in \citet{olivares2023cosmic}, underlining the complexity of Perseus' formation landscape. Additionally, the cloud presents an age gradient, as well as bulk motions indicating the cloud being displaced by the Per-Tau shell \citep{wang2022distributed}.

In this work, we investigate the link between the young clusters IC~348 and NGC~1333, using a novel membership strategy that combines astrometry and photometric variability. By pairing \textit{Gaia} DR3 kinematics with multi-band \textit{North-PHASE} photometry, we aim to identify distributed young populations that are missed by either approach alone and to examine how their variability, disk, and accretion properties relate to the large-scale star-forming structure of Perseus. 

In Sect.~\ref{2_membNdata}, we highlight the use of \textit{Gaia}~DR3 data, together with the wide-field multiband variability from \textit{North-PHASE}. In Sect.~\ref{3_new_members}, we analyse the astrometric substructure of the region, which then allows us to identify new members via astrometry using the Mahalanobis distance. We go on to uncover new members via multi-band variability in Sect.~\ref{3.5-Analysis}, encountering a proper-motion outlier population, and proceed to identify stellar rotational periods. In Sect.~\ref{5_disks} we use this more complete membership to re-examine the fractions of circumstellar disks using \textit{WISE} and \textit{2MASS} infra-red photometry, going on to examine accretion signatures and connecting YSO rotational periods to their disk properties. Finally, we provide our discussion and conclusions in Sects.~\ref{6_discussion} and \ref{7_conclusions}.


\section{OBSERVATIONS AND DATA REDUCTION} \label{2_membNdata}

To study the star-formation landscape in the Perseus molecular cloud, we first used \textit{Gaia} DR3 to find new cluster members. Photometric variability data from the \textit{North-PHASE} legacy Survey \citep{sicilia2024north} were used both to identify additional cluster members missed by the astrometric analysis and to characterise the variability properties of the known population within a 2deg$^2$ field. Finally, \textit{WISE} \citep{wise2010} and \textit{2MASS} \citep{skrutskie2006two} infra-red data were employed to survey the disk population of the region.

\begin{figure*}

    \centering
    \includegraphics[width=1\linewidth]{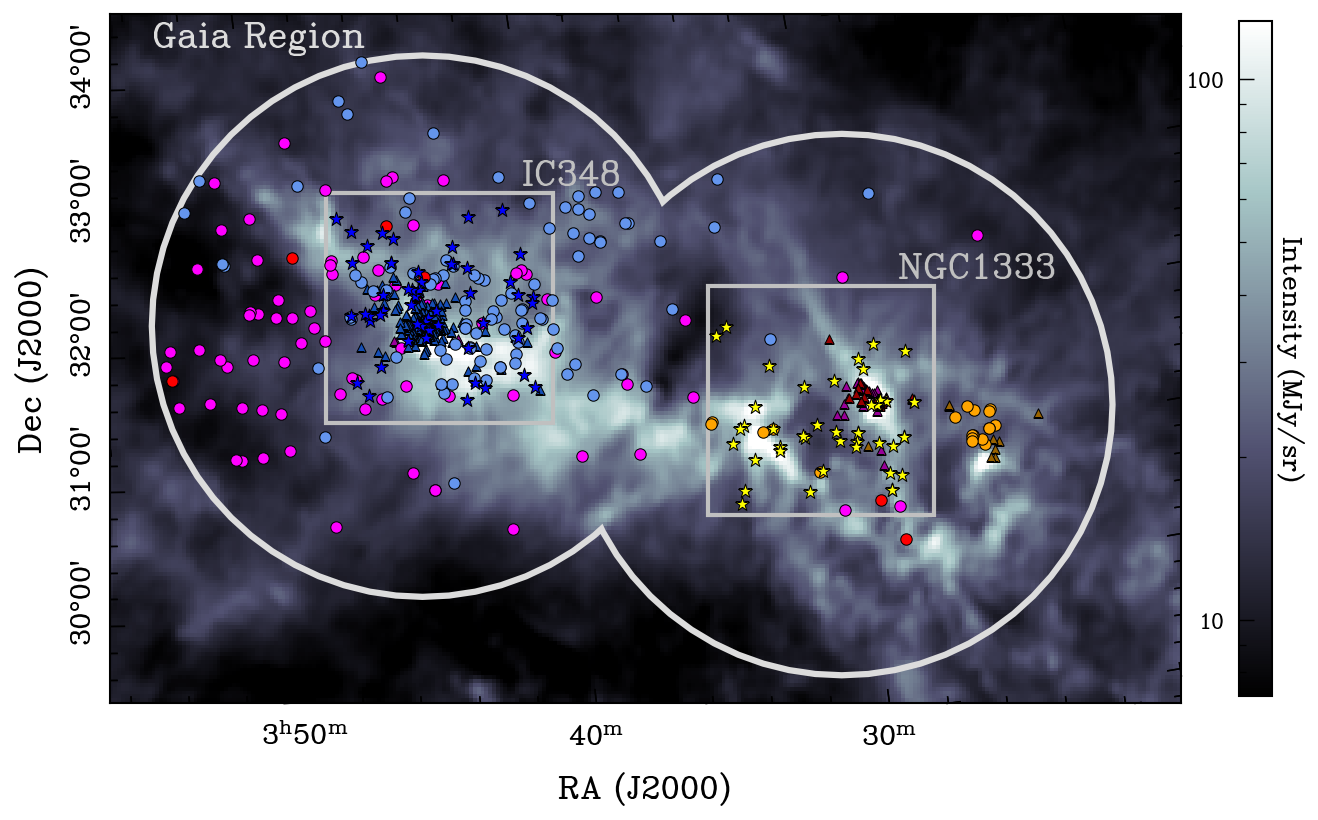}
    \caption{\textit{Planck} dust emission map (857 GHz) of the Perseus cloud \citep{planck2014maps} showing the studied regions. The light grey circles refer to the fields selected from \textit{Gaia} DR3, while dark grey boxes mark the \textit{North-PHASE} FoV's. The kinematic groups of objects discussed in this work are plotted in different colours: IC~348 (light blue), N1333-C (red), N1333-O (magenta) and Autochthe (orange) with newly discovered objects in circles and previous members in triangles. New members identified through variability are marked with stars (blue in the IC~348 field and yellow in the NGC~1333 field). The Planck intensity map is given in MJy/sr, displayed on a logarithmic scale (see side bar).}
    \label{fig:PLANCK}
\end{figure*}

\subsection{Gaia DR3}

\textit{Gaia} DR3 \citep{GaiaDR12016, GaiaDR2HR2018, vallenari2023gaia} serves as the backbone of our membership and cluster-structure analysis. Proper motions were used to identify kinematic subgroups (Section~\ref{3.2_mlm}), while parallaxes and photometry were used to examine distances, colour-magnitude diagrams, and relative age differences.

\textit{Gaia} DR3 data were filtered by employing \textit{Gaia}'s \textit{renormalized unit weight error} (\textit{RUWE}), the current go-to measure of goodness-of-fit while handling \textit{Gaia} DR3 data \citep{lindegren2018re}. The parameter is an astrometric chi-square, which also accounts for the photometry of the source \citep[Eq. 2 in][]{lindegren2018re}. For our study, we consider sources with $RUWE < 1.4$ reliable \citep[following][]{roccatagliata20203d, pelayo2023star}, as objects below this have well-resolved/single-star solutions \citep{lindegren2018re}.

Throughout this work, we used \textit{Gaia} non-variable sources (Gaia NVs) to calibrate \textit{North-PHASE} photometry via synthetic photometry, and to set limits for the variability indices used in Section \ref{4.1_indices}. The selection of these sources is shown in Figure \ref{fig:gaianvs_ic348}, further detailed in Section \ref{calib_sect}.

\subsection{North-PHASE}

\textit{North-PHASE} is a Legacy Survey at the Observatorio Astrofísico de Javalambre (OAJ, PI A. Sicilia-Aguilar) that uses time-resolution to understand variability in young stars and to probe activity on directly unresolvable physical scales \citep{sicilia2024north}. In this work we use \textit{North-PHASE} multi-band light curves to both identify new YSOs through variability and re-examine the known YSO population. 

\textit{North-PHASE} targets six young clusters (1-5 Myr), over 5 years (2023-2028), including both IC~348 and NGC~1333. Observations were obtained with the 83cm JAST80 telescope, which provides a 2 deg$^2$ field of view at a pixel scale of 0.55"/pixel.
The pointings for IC~348 and NGC~1333 are centred at RA = $3^{h}43^{m}45^{s}$, Dec. = $+32^{\circ}17'10"$ and RA =$3^{h}30^{m}55^{s}$, Dec. = $+31^{\circ}18'58"$ respectively, and the data analysed here span the second data release, from 2023 February 3 to 2025 February 4. The survey creates light curves in six filters, Sloan \textit{g, r, i, z},  and the OAJ filters \textit{uJAVA} (not used in this work since there were not enough observations, as it requires dark nights) and \textit{J0660}, which covers H$\alpha$. The details of the observations are given in Table \ref{tab:images_NP_perseus}. As described in \cite{sicilia2024north}, the exposure times for \textit{g}, \textit{r} and \textit{z} are $7$ seconds, with $4$ seconds for \textit{i} and $40$ seconds for \textit{J0660}.

\subsubsection{Photometry}

The existing \textit{JAST80} pipeline was optimised for cosmological surveys \citep[\textit{J-PLUS},][]{cenarro2019j}. Therefore, a new photometry pipeline written in Python had to be developed for stellar variability, \citep{sicilia2024north}, leveraging the \texttt{photutils} package \citep{bradley2016photutils, larry_bradley_2024_13989456}. After accessing the images through the \textit{OAJ}\footnote{\url{tacdata.cefca.es}.}, they were first masked for bad pixels and defects  with \texttt{pyraf} \citep{pyraf2012}, the \textit{Python} implementation of IRAF \citep{Tody1986IRAF}. Subsequently, \texttt{DAOStarFinder} was used to identify objects on each image, and the photometry was done using circular apertures of $R=5pix$, with the background for each source being identified with a $2.5\sigma$ clipped annulus ($8pix<R<15pix$).

To create a reliable catalogue of objects in each field, deep-stacked mosaics were created for each field in every filter with \texttt{montage} \citep{jacob2010montage}. For the stack, only images within a narrow seeing (0.9-1.1") and airmass band (1.0-1.2) were considered, to avoid colour terms. The source detection and photometry for the mosaics followed the same procedure for the individual images. Given that creating the mosaics increases the image distortions and thus coordinate uncertainties, the coordinates of the mosaic photometry catalogues were fixed to match the coordinates of the closest \textit{Gaia} DR3 source, using a simple fit between instrumental and \textit{Gaia} DR3 photometry to select the best match. It was noted that some low-mass objects only seen in the $z$-band do not always appear in \textit{Gaia} DR3, warranting a different future approach for their study using \textit{North-PHASE}.

\begin{table*}[t]
    \centering
    \begin{tabular}{lllllrrrrr}
    \cline{5-10}
          & & & & Filter & gSDSS & rSDSS & iSDSS & zSDSS & J0660 \\
         \hline
         Field & RA (hh:mm:ss) & Dec. (dd:mm:ss) & Dates & Exp. time (s) & 7 & 7 & 4 & 7 & 40  \\
         \hline
         \hline
        IC~348& 03:43:44.83 & +32:17:09.65 & 02/23 & $N^o$ all images & 316 & 333 & 332 & 328 & 330 \\
          & &  & - 02/25 & $N^o$ mosaic images& 8 & 47 & 43 & 55 & 40 \\
         & & & & $N^o$ of objects & 3932 & 9030 & 10223 & 11565 & 10033 \\
         \hline
        NGC~1333 & 03:30:55.34 & +31:18:57.99 & 02/23 & $N^o$ all images & 293 & 337 & 333 & 349 & 351\\
           & & & - 02/25 & $N^o$ mosaic images & 21 & 47 & 49 & 45 & 43\\
        & & &  & $N^o$ of objects & 4211 & 9418 & 10732 & 10955 & 8793\\
         \hline
    \end{tabular}
    \caption{Summary of the first two years of \textit{North-PHASE} observations. The number of images observed in each band is listed along with exposure times, number of sources detected, and number of images used for the reference mosaics.}
    \label{tab:images_NP_perseus}
\end{table*}

The mosaic photometry data were also used as the reference for the relative calibration. The individual image photometry tables were cross-matched to the reference mosaics using \texttt{STILTS} \citep{taylor2006stilts}. A custom Python script was used to cross-calibrate the objects and obtain the instrumental light curves for the objects, relative to the mosaic data.

\subsubsection{Data quality and absolute calibrations}\label{calib_sect}

The base source list for each \textit{North-PHASE} field was obtained from the $r$-band mosaic. Saturated sources in the \textit{North-PHASE} photometry were removed from this list, setting a limit of 13.1 and 12.7 mag for the instrumental photometry in the \textit{rSDSS} band for the IC~348 and NGC~1333 fields, respectively. Sources closer than $\sim$10 pixels to the image edge, where the variability is compromised, were also removed.

Relatively worse-quality nights were identified and removed using the observation notes of the individual nights along with their full width at half maximum (FWHM) and air mass values. Good nights were selected, keeping a fine balance of maintaining overall the data quality while maximizing the number of nights used to trace light curves and variability. Two additional criteria were used to measure the quality of the data on each source, with variations for the \textit{Gaia} NVs tracking poor quality nights. These were the aperture flag, which tracks deviations in the aperture correction of individual stars using \textit{3pix} and \textit{5pix} and comparing with the night average; and the background flag, which compares the background of each source with the field median background. Using this, the quality of each night was examined, with a night marked as bad if the median aperture or background flag for all targets exceeded 1.3 times the median over all nights. In doing all this, 4-8\% of nights were removed, depending on the filter. 

For the absolute calibration of \textit{North-PHASE} photometric magnitudes, \textit{Gaia} DR3 BP/RP (XP) spectra were used to create synthetic photometry. This was done through the \texttt{GaiaXPy} Python package \citep{ruz2024gaiaxpy} and the \textit{JAST80} telescope's filter bands - obtained from the Spanish Virtual Observatory's Filter Service \citep{rodrigo2012SVO, rodrigo2020SVO} - using the package's \texttt{generate} function. The absolute calibration was improved from that in \citet{sicilia2024north}, with a one-band calibration of the form $m_{x,cal} = A + Bm_x$ (where $m_x$ is a specific photometric filter) rather than an offset. The results of the calibration are presented in Appendix \ref{z3_Calibration}, in Table \ref{tab:linear} for each of the IC~348 and NGC~1333 \textit{North-PHASE} fields.

The same procedure was followed for the calibration of isochrone models, generating synthetic photometry in both the \textit{North-PHASE} and the desired photometric system. The relation between them was characterised, with the transformation applied to the isochrones. This was done for the \textit{IPHAS} \textit{r}, \textit{i} and H$\alpha$. The resulting fit parameters between the two systems are given in Table \ref{tab:multi_iphas_ps1_offsets} of Appendix \ref{z3_Calibration}.

\subsection{Ancillary data}

Infra-red (IR) photometric data from \textit{WISE} and \textit{2MASS} were used to identify excess emission due to the presence of protoplanetary disks. For \textit{2MASS}, we used a 2" matching radius. Given our use of \textit{WISE}'s $W_1$ and $W_2$ bands exclusively, we opted to use the median value of \textit{NEOWISE} light curves \citet{mainzer2011Neowise}, obtaining a more accurate baseline for variable objects. The data were accessed through the \textit{IRSA Gator} portal\footnote{\url{https://irsa.ipac.caltech.edu/applications/Gator/}}, using a 3" matching radius. The \textit{NEOWISE} light curves were filtered to ensure good-quality data following the criteria established in \citet{koenig2014neowise}, 

\begin{equation}
    W1_{\chi2}< (W1_{snr} - 3)/7
\end{equation}
and
\begin{equation}
    W2_{\chi2}< (0.1 \times  W2_{snr}- 0.3)\,
\end{equation}
where  $W1_{\chi2}$ and $W2_{\chi2}$ are the reduced $\chi^2$ of the profile-fit photometry measurements, and $W1_{snr}$ and $W2_{snr}$ are the profile-fit measurement signal-to-noise ratio, for both $W_1$ and $W_2$ bands.

Using median values derived from the \textit{NEOWISE} light curves ($W_1$ and $W_2$), we found that 13\% of objects display a difference of $> 0.1$ mag from their corresponding $AllWISE$ measurements. Example NEOWISE light curves are shown in Fig.~\ref{fig:neowiselcs}, and the distribution of differences between the median NEOWISE and AllWISE magnitudes is shown in Fig.~\ref{fig:neowise_dist}. Further details are provided in Appendix~\ref{z3_Calibration}.


\section{The structure of Perseus through Gaia}
\label{3_new_members}

In this section, known members with high-quality \textit{Gaia} DR3 astrometry are used to pin down the kinematic structure of the region using the Maximum Likelihood Method \citep[MLM,][]{lindegren2000astrometric}, identifying the most reliable astrometric subclusters. We then searched the surrounding Gaia field for additional sources consistent with these populations using the Mahalanobis distance \citep{mahalanobis1936generalized} for all objects in the region. The first stage determines the group parameters; the second identifies additional candidate members. The \textit{Gaia} photometry of these sources is then examined to further understand the subcluster properties.

\subsection{Revising membership in Perseus}
\label{sec:revisiting_membership}

We used \textit{Gaia} DR3 \citep{GaiaDR12016, GaiaDR2HR2018, vallenari2023gaia} astrometry data of known members. An initial catalogue of sources was gathered from \textit{SIMBAD}, obtaining  702 and 348 literature members of IC~348 and NGC~1333, respectively. To these, we further added 10 objects pertaining to the \textit{Autochthe} moving group identified by \cite{pavlidou2022star}. This catalogue was matched with \textit{Gaia} DR3 using a 0.5" matching radius, retaining 480 and 117 objects, ($\sim57\%$) of the original member list. Of these, 8 objects were rejected as members due to coordinates inconsistent ($RA<50^\circ$, $Dec<26^\circ$) with the Perseus region. 

This list of members was then initially classified based on objects with a reliable astrometric solution (\textit{RUWE} $< 1.4$), and their parallax band \citep[both clusters within $2.2 < \varpi < 4.1$ mas][]{cantat2020clusters}, resulting in four classifications. Sources with good \textit{RUWE} in the required parallax band were taken as members (412), while those objects with unreliable \textit{RUWE} ($>1.4$) and required parallax are considered potential members (44). Additionally, objects with unreliable \textit{RUWE} and parallax inconsistent with the region were considered unlikely members (17), while those with no \textit{Gaia} DR3 parallax were marked as unknowns (36). Finally, sources with good \textit{RUWE} and parallax inconsistent with the cluster were rejected, including those with inconsistent coordinates (98). The complete list of these objects including rejected, known and new members found in this work is given in Table \ref{tab:known_members}.

\subsection{Clustering analysis by Maximum Likelihood Method}\label{3.2_mlm}

To model the distribution of the astrometric parameters, we use a purely observational approach similar to \citet{roccatagliata20203d} and \citet{pelayo2023star} to study Taurus and IC~1396. We assume that the Perseus star-forming region is made up of multiple subclusters each characterised by a 3D multivariate Gaussian, similar to what is done by \citet{lindegren2000astrometric}.
We follow the method established in \citet{roccatagliata2018cham, roccatagliata20203d}, which assumes uncorrelated mean parallaxes and proper motions of each subcluster. We choose Gaussians components as this is a purely observational study, with the real structure of the region is not known, which precludes the use of more complex models that may represent the actual distribution of stars. Further details of the MLM are described in Appendix \ref{z2_MLM}.

To identify these subgroups, we first selected the members with only the best quality \textit{Gaia} data, namely those with a fractional parallax error $< 0.25$, and $ G_{Gaia} < 18$ mag, in addition to the requirements from the previous section. This magnitude cut-off limits the introduction of noise by fainter, poorly-resolved objects \citep{luri2018gaia}, and displays a completeness of 100\% for the \textit{Gaia} field in Fig. \ref{fig:PLANCK}, determined with the \texttt{gaiaunlimited}\footnote{\url{https://gaiaunlimited.readthedocs.io/}} Python package's \texttt{DR3SelectionFunctionTCG} function. These strict quality cuts guarantee a representative sample of cluster members with minimal contamination and small uncertainty, both required for the MLM \citep{roccatagliata20203d,pelayo2023star}.

After applying our criteria, 199 and 59 members with high-quality data remained from IC~348 and NGC~1333 respectively. Further adding 9 more filtered objects from \textit{Autochthe}, we were left with 267 objects in our astrometric study sample of our initial 607. This represents $\sim$44\% of the objects with \textit{Gaia} DR3 data available. Given that the MLM considers only parallaxes and proper motions, the spatial structure of the subclusters emerges independently of the positions in the sky of the objects, which allows us to use it to study their physical nature. 

Having produced a sample with reliable astrometry, we used these 267 Perseus members with high-quality \textit{Gaia} DR3 data to formulate our initial guesses for the region's kinematic substructure. The MLM was implemented in a custom \textit{Python} program following \citet{pelayo2023star}. The likelihood is calculated along a pre-defined grid in ($\varpi$, $\mu_\alpha$, $\mu_\delta$) space centred on the guess parameters, iterating on each grid point to refine the result. The grid is dynamic and refined over two iterations. The first iteration runs through a static grid, calculating the average, standard deviation and number of stars at the highest likelihood. The second iteration uses the first iteration's values to produce a new estimate of the likelihood, meaning that the grid converges towards the location of maximum likelihood. Different values of the grid are used to probe the parameter space and to test for convergence of the final subcluster structure. The final grid used 25 points along each dimension, spanning the 3$\sigma$ range. Each object’s membership probability is then calculated, with our requirement being $P_{ij}>0.8$ for assignment to a single subcluster corresponding to posterior odds greater than 4:1 relative to all others combined. The initial guesses subdivided the PM space into 8 parts, with this many groups allowed for as our algorithm implementation removes subclusters to converge to the final configuration, but does not add any.

We found that the separation of subclusters 1 and 4 was dependent on the grid resolution, with the highest-resolution run combining them into a single cluster. Given their distinct separation in $\mu_\alpha$ (seen in Fig. \ref{fig:PM_new_old}) and the previously identified Autochthe association \citep{pavlidou2021substructure}, we adopted a division at 7 mas/yr. This significantly reduced the standard deviation of the IC~348 subcluster from 1.47 to 0.56 mas/yr, and is further supported by differences in age and disk fraction (Section \ref{5_disks}). Two additional sources lying more than  $3\sigma$ from the adopted cluster averages were further removed from these groups and their parameter estimates. This division is an additional classification choice rather than an automatic outcome of the highest-resolution fit.

Furthermore, we retained only subclusters with at least five reference members, thus removing 6 objects across 4 small subclusters. Additionally, there were 8 reference members that could not be assigned uniquely to just one subcluster (for all groups), although their combined membership probability across two groups exceeded 80\%. These were retained as members of Perseus that occupied intermediate locations in astrometric space.

Our application of the MLM methodology identified four astrometric subclusters that we have named IC~348, N1333-C, N1333-O, and Autochthe (in Tab. \ref{Main results clusters}), retaining names but not populations of previously known associations. The results indicate that IC~348 is a largely monolithic group, and that N1333-C is concentrated towards the classical NGC~1333 cluster, with Autochthe consistent with previous identification in \citet{pavlidou2021substructure}. However, N1333-O has an extended spatial distribution that overlaps with both IC~348 and NGC~1333, tracing a candidate bridge population across the entire star-forming region (see Fig. \ref{fig:PLANCK}).

\begin{table*}[ht]
    \centering
    \caption{Subcluster parameters obtained from the maximum likelihood analysis. The statistics are based on the $N_{mem}$ group, as $N_{new}$ are new astrometric members found via the Mahalanobis distance. The $N_{tot}$ value is the new total of astrometric members in each group.}
    \begin{tabular}{lllllllll}
    \hline
    Subcluster & Name & $\varpi$ (mas) & Distance (pc) &  $\mu_\alpha$ (mas/yr) & $\mu_\delta$ (mas/yr) & $N_{mem}$ &  $N_{new}$ & $N_{tot}$\\
    \hline

1 & IC~348 & 3.18 $\pm$ 0.17 & 314.20 $\pm$ 16.7 & 4.51 $\pm$ 0.56 & -6.38 $\pm$ 0.59 & 190 & 101 & 291 \\

2 & N1333-C & 3.33 $\pm$ 0.11 & 300.49 $\pm$ 11.0 & 8.18 $\pm$ 0.49 & -10.29 $\pm$ 0.44 & 15 & 8 &  23 \\

3 & N1333-O & 3.39 $\pm$ 0.22 & 294.99 $\pm$ 18.4 & 6.56 $\pm$ 0.41 & -9.83 $\pm$ 0.57 & 37 & 83 & 120  \\

4 & Autochthe & 3.38 $\pm$ 0.10 & 296.15 $\pm$ 8.6 & 7.94 $\pm$ 0.35 & -8.07 $\pm$ 0.30 & 9 & 19 & 28 \\

    \hline

    \end{tabular}

    \label{Main results clusters}
\end{table*}

\subsection{Identifying new astrometric members}\label{sect:maha}

Having identified the cluster structure of the region with the MLM, we then searched for new members consistent with this structure using the Mahalanobis distance \citep{mahalanobis1936generalized}. To do this, we first selected all objects with \textit{Gaia} DR3 in a 2$^{\circ}$ radius centered on both IC~348 and NGC~1333 (RA = $3^{h}44^{m}32^{s}$, Dec. = $+32^{\circ}09'32"$, RA = $3^{h}29^{m}11^{s}$, and Dec. = $+31^{\circ}08'18"$), resulting in a field of $\sim$24 $\deg^2$ (light grey area on Fig. \ref{fig:PLANCK}). This collection was filtered using the same criteria used for our sample of members, described at the beginning of this section.

The Mahalanobis distance is analogous to Gaussian distance in multi-dimensional space and can thus be converted to Gaussian probability (e.g. a Mahalanobis distance of 2 corresponds to a probability of $2\sigma$, or $\sim 95\%$). From this calculation, objects with probability of belonging to a subcluster over $80\%$ are considered probable members of an astrometric group, following \citet{roccatagliata20203d}.

\begin{figure}
    \centering
    \includegraphics[width=1\linewidth]{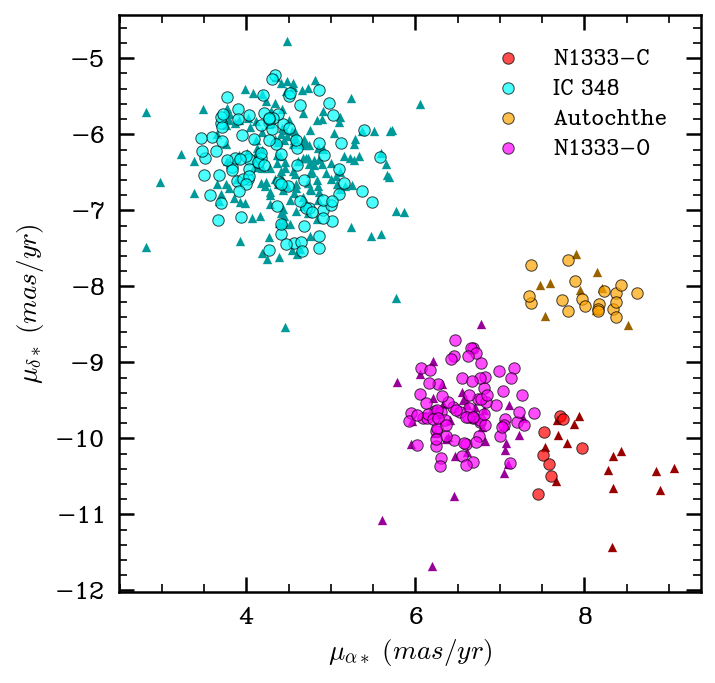}
    \caption{Proper motion plot of the kinematic subclusters identified by the MLM (triangles) and with new objects identified through the Mahalanobis distance (circles). }
    \label{fig:PM_new_old}
\end{figure}

\begin{figure}
    \centering
    \includegraphics[width=1\linewidth]{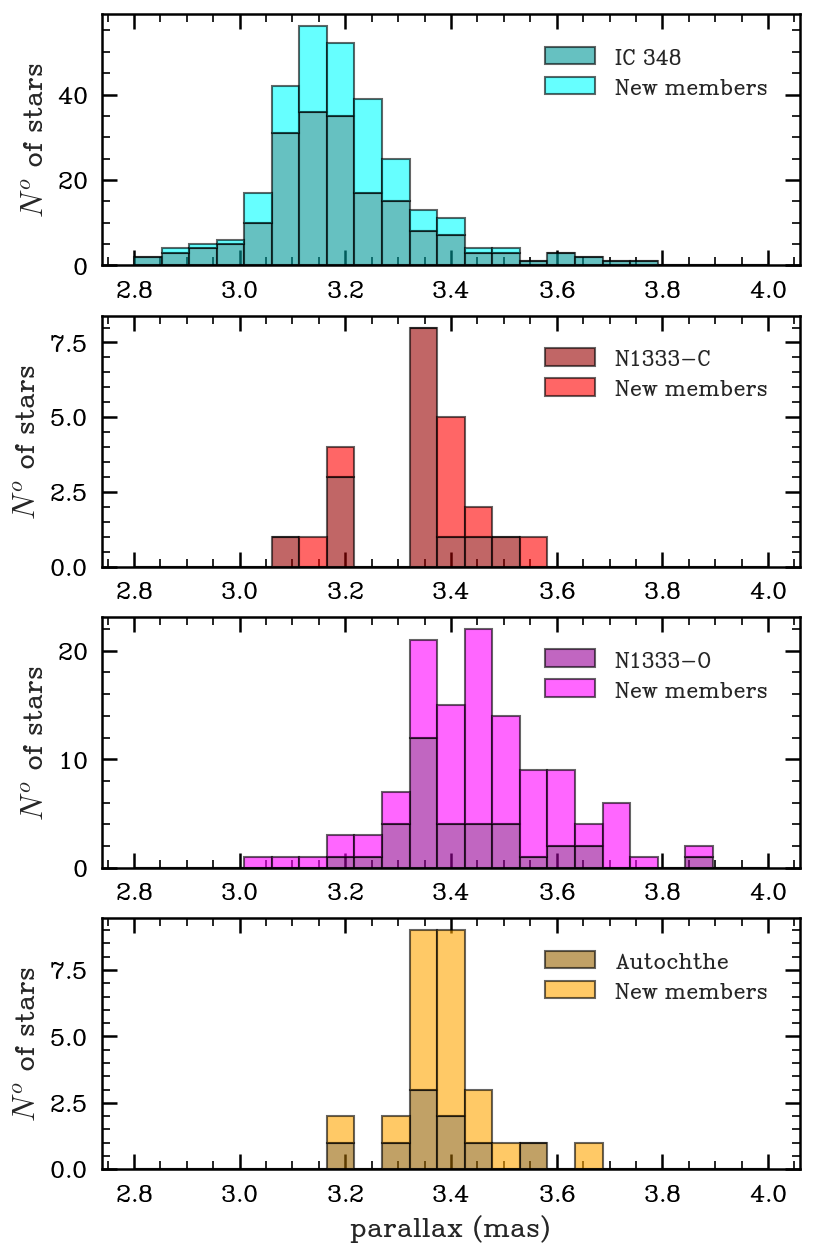}
    \caption{Stacked parallax histograms of each of the four groups. The known members used for the MLM analysis are below (dark colours), with the new objects found stacked on top (light colours). Note the clear difference in bulk parallax between some of the groups (especially IC~348 and the rest).}
    \label{fig:Para_new_old}
\end{figure}

Using the Mahalanobis distance, we identify new members in all four groups: 101 in IC~348, 8 in N1333-C, 83 in N1333-O and 19 in Autochthe. As such, a total of 211 candidate young stars that satisfy the criterion were identified (Table \ref{Main results clusters}), displayed on Fig. \ref{fig:PM_new_old}, \ref{fig:Para_new_old}.

Local field contamination that could affect the recovery of cluster candidates via the Mahalanobis distance was investigated by applying the same astrometric quality cuts and method to four neighbouring fields beyond the Perseus cloud, chosen to ensure similar background\footnote{For the geometry tested, projection changes the compared proper-motion component by less than 1\% across the 7.4$^\circ$ field, smaller than the fractional proper-motion dispersions of the adopted groups.}. The use of real data rather than simulations ensures that the comparison is done against a realistic case, rather than a model that may not be adequate for the complexity of young star forming regions.
Four neighbouring control fields of radius $0.2\deg$ were examined, with no sources satisfying membership to any subclusters found in three of them, with these providing an empirical signal of low contamination, with these results shown in Table \ref{tab:control_fields}. The fourth field will be discussed in Section \ref{6_discussion}.

Additionally, the recovery of simulated members via the Mahalanobis distance was tested against an unrelated comparison field. The methodology used is described in full in Appendix \ref{z2_MLM}, with the full confusion matrix for the ten synthetic runs in Fig. \ref{fig:mlm_confusion}, and the full metrics in Tab, \ref{tab:synthetic_performance}. Across ten independent sets of simulated members we obtained a mean precision of $99.01 \pm 0.02$\%, recall of $80 \pm 2$\%, an accuracy of $97.9 \pm 0.2$\%, and $F_1$ score of $88 \pm 1\%$. The uncertainties are the standard deviations of each metric across the ten runs. In this test, the method recovered close to four fifths of the injected members passing the quality cuts while introducing very few comparison-field sources, which serve as our measure of field contaminants. These results support the use of the subclusters found by the MLM for finding additional members with the Mahalanobis distance. As a complementary internal consistency check, the observed-data selection recovered 214 of the 251 reference members used to characterise the subclusters, giving us a recall of $85.3\%$ in the field studied.

\subsection{Ages and extinction for the proper motion groups}\label{3.4_extinction}

\begin{figure*}
    \centering
    \includegraphics[width=1\linewidth]{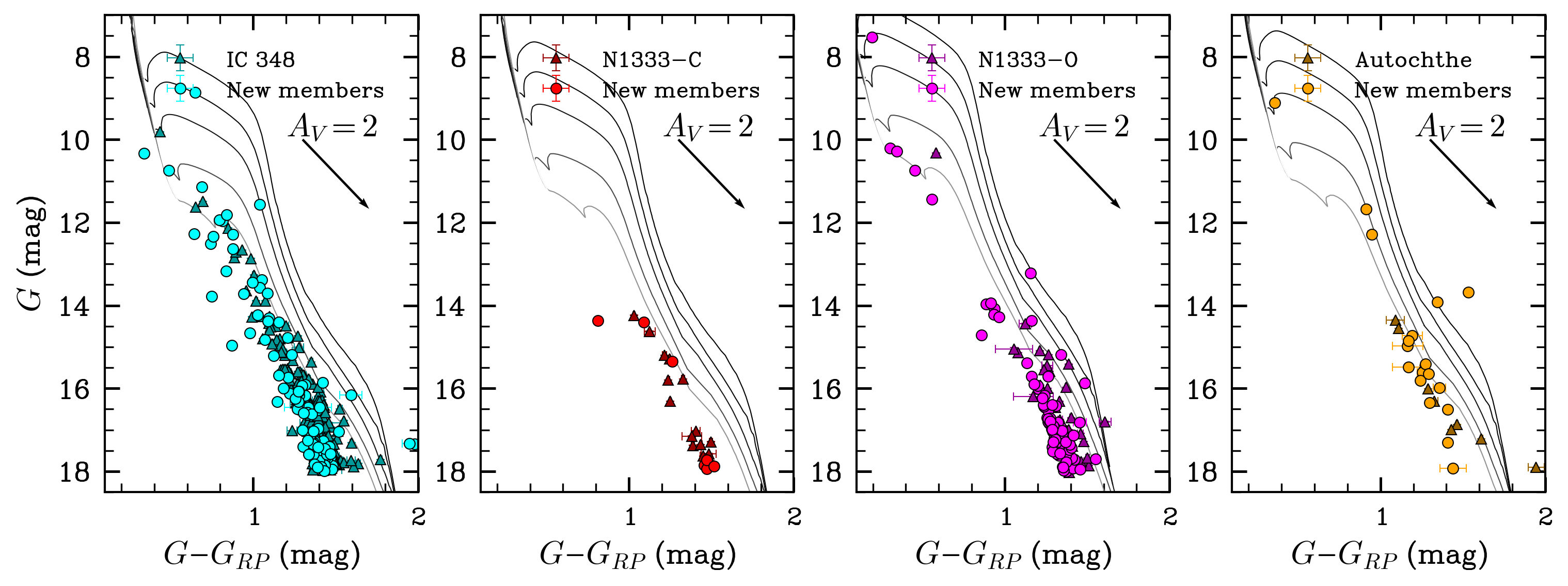}
    \caption{Colour-magnitude diagrams (\textit{G} vs. \textit{$G-G_{RP}$}) for the different groups or subclusters, IC~348, N1333-C, N1333-O and Autochthe (see labels). The PARSEC isochrones are shown as lines (from darkest to lightest: 0.5, 1, 2, 5, 10 and 20 Myr), corrected by the median extinction from \textit{Gaia}. An extinction vector of $A_V = 2$ mag shown as a black arrow.}
    \label{fig:CM_Subpops}
\end{figure*}

\textit{Gaia} DR3 photometry \citep{vallenari2023gaia} was used to construct colour-magnitude diagrams (CMD, Fig. \ref{fig:CM_Subpops}), to qualitatively compare the subcluster member masses and age distributions. The age estimates are based on \textit{PARSEC} stellar isochrone models rendered for the \textit{Gaia} DR3 photometric system available (IMF: \citealt{kroupa2001variation, kroupa2002initial}, extinction: \citealt{cardelli1989relationship,odonnell1994rnu}), accessible on the \textit{CMD 3.9} webpage, provided by the Osservatorio Astronomico di Padova\footnotemark \citep{bressan2012tracks, chen2014parsec, chen2015massive, tang2014parsec, marigo2017parsecColibri, pastorelli2019parsec, pastorelli2020parsec}.

To account for reddening, we adopted the median extinction from \textit{Gaia} DR3 for each population, providing representative shifts of the isochrones for qualitative age comparisons in the CMDs, seen in Fig. \ref{fig:CM_Subpops}. The choice was preferred due to it resulting in the lowest level of noise, in particular, when combined with isochrones that run somewhat parallel to the extinction vector, as well as to avoid systematics from the use of individual extinctions that do not cover the collection of members used in this work. Additionally, since \textit{Gaia} derives extinction simultaneously with the astrometric and photometric parameters, and because the subcluster members were selected to have high-quality \textit{Gaia} data, we considered the \textit{Gaia} DR3 extinction estimates sufficiently reliable for this analysis. We obtained median $A_V$\footnote{Using the conversion $A_V=A_G/0.83627$.} values of 2.64, 2.46, 1.40, and 2.18~mag for IC~348, N1333-C, N1333-O, and Autochthe, respectively, with corresponding sample standard deviations of 1.43, 2.29, 0.96, and 1.14~mag. These were obtained from 191, 11, 76, and 14 stars with available data, respectively. 

Our median extinctions are in general agreement with previous published values, despite differences in sample selection and methodology. For IC~348, published values generally lie between $A_V \simeq 2$ and $3$~mag \citep{vcernis1993interstellar,cavallo2024clusters,hunt2023clusters,cantat2020clusters}, with a comparison using 124 of our IC~348 members with counterparts in the \texttt{StarHorse2} catalogue \citep{anders2022horse} giving $A_V = 2.8 \pm 1.9$~mag, also consistent with our chosen $A_V$ value. For NGC~1333, published estimates span approximately $2$-$3.3$~mag \citep{cavallo2024clusters,hunt2023clusters,cantat2020clusters}, with \citet{cernis1990extNGC} reporting a lower limit of $A_V \gtrsim 1.8$~mag. However, these studies generally do not distinguish between N1333-C and N1333-O, limiting direct comparisons with our individual subclusters. Our estimate for Autochthe is likewise close to the optical extinction of approximately $2$~mag suggested by \citet{pavlidou2021substructure}.

The colour-magnitude diagrams displayed in Fig. \ref{fig:CM_Subpops} qualitatively suggest that N1333-C and Autochthe host younger populations than IC~348, while many of the newly identified N1333-O members occupy loci consistent with older ages.

\footnotetext{\url{https://stev.oapd.inaf.it/cgi-bin/cmd}.}

\section{variability to complete the YSO census}\label{3.5-Analysis}

In this section we use \textit{North-PHASE} photometric variability to identify new YSOs to complete the astrometric cluster membership, and characterise the variability properties of the known population in IC~348 and NGC~1333. We classify the detected variables through their light curves and periodic behaviour.

\subsection{Finding young stars via variability}\label{4.1_indices}

Following \citet{sicilia2024north}, variability was identified using the \textit{Stetson} index \citep{Stetson1996indices} and a modified version of the \textit{SA04} index \citep{SiciliaAguilar2004CepOB2Index}; (Appendix \ref{ap:members_variability}). The indices were calculated using data obtained between February 2023 and February 2024, when the photometric quality was highest.

\begin{figure}
    \centering
    \subfloat{\includegraphics[width=0.45\textwidth]{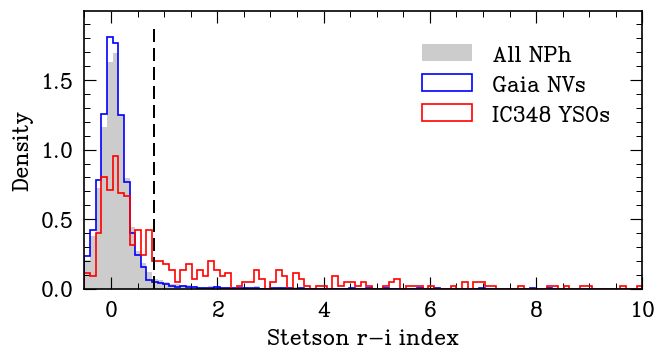}}
    \\
    \subfloat{\includegraphics[width=0.45\textwidth]{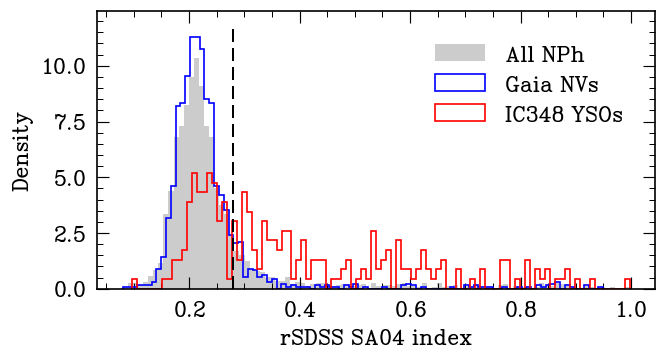}}
    \caption{Normalised histograms of some of the variability indices of objects in the \textit{North-PHASE} IC~348 field. For comparison, the whole collection of sources in the field (grey, 'All NPh') is shown in contrast with the Gaia NVs (blue), used to determine the cutoff (vertical dashed black line) and the YSO (in red). Top: Stetson $r-i$ index. Bottom: SA04 index for the \textit{rSDSS} filter.\label{fig:indices}}
\end{figure}

Example distributions of the \textit{Stetson} and \textit{SA04} indices are shown in Fig. \ref{fig:indices}. The Stetson indices were applied to all combinations of broad band filters, while the \textit{SA04} indices were calculated for all individual bands, including J0660/H$\alpha$. The limits were determined by comparing the distributions of all objects, the Gaia NVs, and the known YSOs in the field, as in \citet{sicilia2024north}. The different limit for H$\alpha$ filter reflects its slightly different behaviour, also seen in other clusters such as Tr37 \citep{sicilia2024north}. The limits adopted for variability were determined using Gaia NVs, resulting in $Stetson_{xy} > 0.8$ for any filter pairs $x$ and $y$, $SA04_x > 0.28$ for $griz$ bands, and $SA04_{J0660} > 0.7$. Sources were selected when they exceeded the thresholds in at least three Stetson indices, at least three SA04 indices, or at least two indices of each type, providing evidence of variability across multiple bands or band pairs and minimising the effect of photometric noise in the identification of variable stars. For \textit{Gaia} NVs that fit these criteria, visual inspection identified genuine \textit{North-PHASE} variability in 0.9\% of sources. The detectability of this variability is probably linked to the difference in cadence between \textit{Gaia} and \textit{North-PHASE}, and to the variability selection criteria. Thus, the reference sample serves as an empirical low-variability comparison, and not a set of sources guaranteed to be constant at all epochs. Note that as the fraction is very small, this does not affect the overall calibration, where outliers are routinely sigma-clipped.

\begin{figure}
    \centering
    \includegraphics[width=1\linewidth]{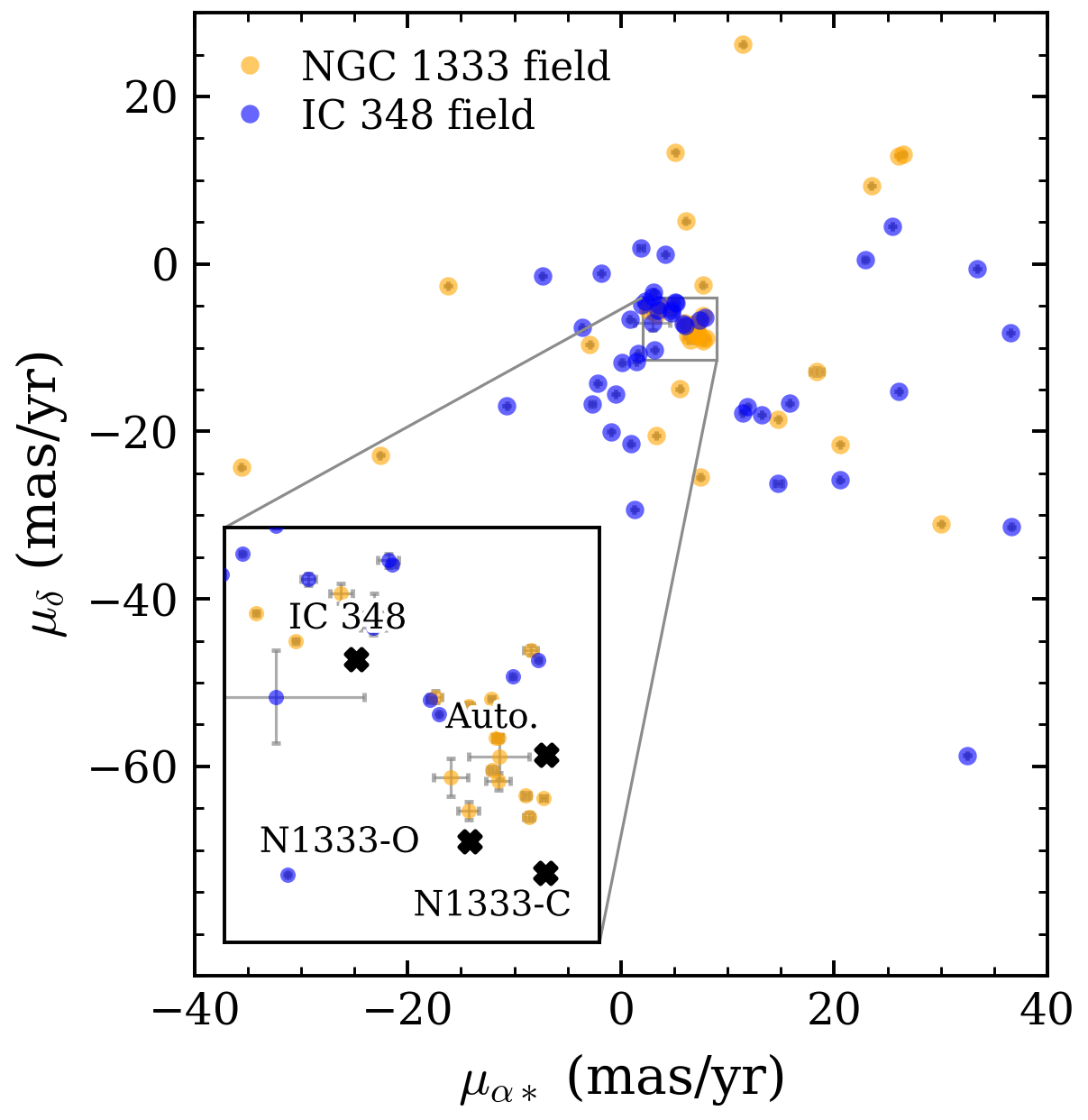}
    \caption{Proper motions of new cluster members found through variability in the IC~348 (blue) and NGC~1333 (orange) \textit{North-PHASE} fields, with the astrometric subcluster centers (black crosses). Autochthe is abbreviated as Auto. Note that newly identified members from variability are primarily outliers in PM compared to the four subclusters identified. The inset shows the inner region containing the subcluster centres where we see objects occupying intermediate astrometric locations.} 
    \label{fig:NPMembs}
\end{figure}

Given that young stars are not the only variables expected in the field, we first selected sources with parallaxes $2.2<\varpi<4.1$~mas. After manually excluding two CMD outliers in the NGC~1333 field (shown in Fig.~\ref{ap:fig:cmd_variables}), we find 205 and 82 variable members in the IC~348 and NGC~1333 fields, respectively. Of these 287 sources, 247 are classified as members and 40 as probable members according to our membership criteria in Sect. \ref{sec:revisiting_membership}. By further removing objects previously identified via astrometry, we found 55 and 39 new candidates in the two fields, of which 80 are members (45 in IC~348 and 35 in NGC~1333) and 14 probable members (10 and four, respectively). These are flagged as such in Tab. \ref{tab:known_members}.

As expected, since the first member selection was done based on astrometry, the new members added from the variability study are strongly biased towards proper motion outliers that are missed by the MLM. To study these, the 80 new members found via variability were examined, given their reliable \textit{Gaia} DR3 data (RUWE~$<1.4$) and and parallaxes within $2.2<\varpi<4.1$~mas. Their proper motions are shown in Fig. \ref{fig:NPMembs}, compared to the centres of the four groups in Table 2. Excluding objects with proper motions in the region consistent with the kinematic subclusters ($\mu_{\alpha} = (2,9)$, $\mu_{\delta} = (-11,-4)$, both in mas/yr), we identify 50 true proper motion outliers (54 including previously known sources that fit this criteria). Unveiling the complete population beyond astrometry allows us to study the differences between the subcluster members and the kinematic outliers in the region, a task impossible to do without variability data.

In addition to identifying new members, the variability data also provide information on the previously known astrometric population. In fact, for the astrometric YSO population identified in Sect. \ref{3_new_members}, 323 objects within the North-PHASE field are found to have light curves. From these, we found 153 (47\%) to be variable, a similar proportion to what is seen for YSO in IC~348 and NGC~1333 by \citet{Froebrich2018HOYS}

\subsection{Types of variability via periodicity}
\label{4.2variaperio}

\begin{figure}
    \centering
    \includegraphics[width=1\linewidth]{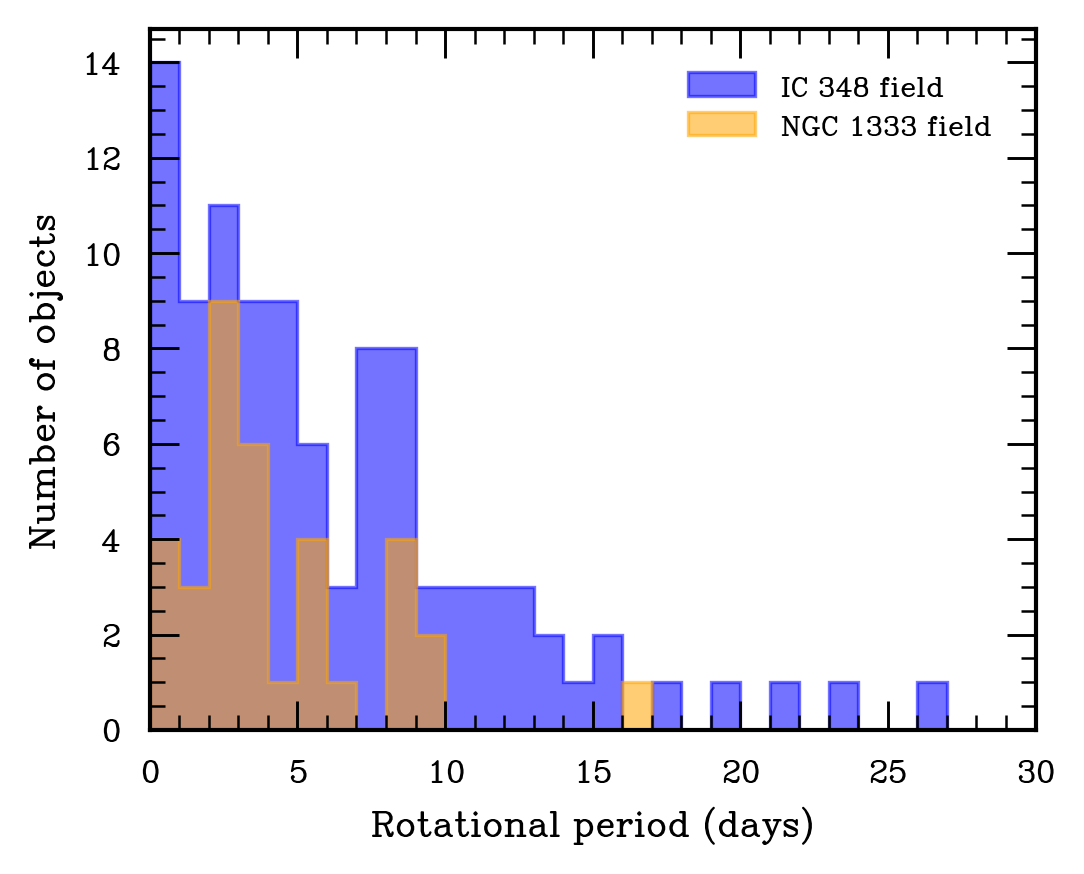}
    \caption{Histogram of all revised objects with significant periods found in the \textit{North-PHASE} fields for IC~348 and NGC~1333. Important differences with other surveys include the detection of a substantial number of objects with sub-day periods and longer periods over 10\,d.}
    \label{fig:rot_per_hist}
\end{figure}

\begin{figure*}
\begin{tabular}{ccc}
  \includegraphics[height=41mm]{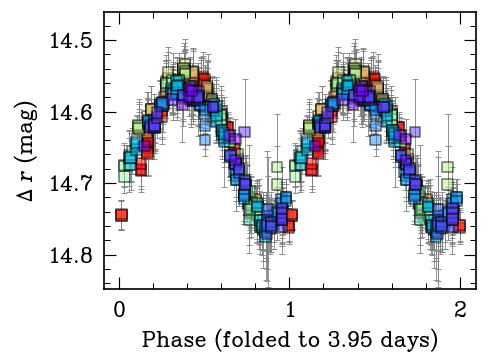} &  
   \includegraphics[height=41mm]{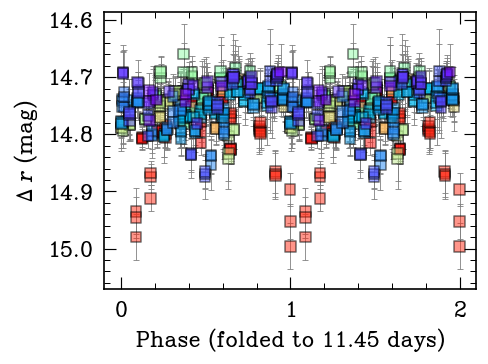} &   \includegraphics[height=41mm]{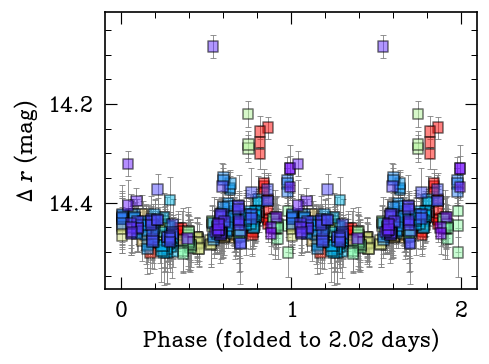} \\
{\bf \large {One spot}} &  {\bf \large {Dips}} &  {\bf \large {Flares/Bursts}} \\[6pt]

\end{tabular}
\caption{Examples of phase-folded YSO light curves from IC~348 and NGC~1333. Colour is used to mark epoch, with red being the earliest and purple the latest cycle for each object. The magnitudes in all figures are instrumental. Shown above are: (left) a star with a spot, resulting in sinusoidal variations; (middle) a star with quasi-periodic dips;
(right) a star with bursts or flares, showing as well a 2.02 day period due to rotation.}
\label{fig:phase_fold_all}
\end{figure*}

The light curves of the variable objects were examined for periodic behaviours using Lomb-Scargle periodogram analysis \citep{Lomb1976periodogram, Scargle1982periodogram}. A custom \textit{Python} program was written with the \texttt{LombScargle} implementation in \textit{astropy} \citep{astropy:2013, astropy:2018, astropy:2022}. Periods between 0.1 days and $1/3$ of the available JD range were searched for, done independently for all \textit{North-PHASE} bands.

To minimise contamination, sources considered as periodic only if they showed the same period (within $\sim$5\%) in two or more bands with false-alarm probabilities (FAP) below $10^{-4}$. When multiple candidate periods satisfied these criteria, we adopted the solution with the lowest normalised dispersion, $\sigma_{p}/\overline{p}$. This procedure was implemented with a custom Python program, grouping periods in log-space to maintain the same search tolerance for similar periods over the entire range. Additionally, periods within 1\% of signals associated with the 1-day sampling frequency (0.5, 1 and 2 day signals) were excluded. 

Each object flagged as periodic was further visually reviewed by examining the object's light curve phase-folded by its period (see Appendix \ref{z1_members}). Objects that passed the criteria but had too many peaks in the Lomb-Scargle periodogram above the false alarm limit - and were thus extremely affected by noise - were removed from the catalogue ($\sim$25\% of the original sample), as the FAP is not reliable in all cases \citep{sicilia2020j1604}. This procedure yielded robust rotational periods for 99 stars in IC~348 and 35 stars in NGC~1333 for objects within the required parallax band (Table \ref{tab:periods_table}). For our YSOs, we observed a typical period range between our lower limit of 0.1 days, up to $\sim$ 27 days, as seen in Fig. \ref{fig:rot_per_hist}. There are three objects with periods exceeding this limit, included in the collection of periods as to not discard them as potential YSOs with long rotational periods \citep{jarvinen2025slowrotatorHerbig}. Similarly, rare very short periods will require further investigation since some could include pulsations\footnote{The periods of these objects are marked with a ':' in their period column, in Tab. \ref{tab:periods_table}}.

Finally, the entire sample of variable objects was classified visually based on the behaviours of phase-folded light curves: rotational modulation, dips and bursts or flares (see examples in Fig. \ref{fig:phase_fold_all}). For objects that did not have a clear period, we classified them as non-periodic, and searched for consistent dimming or brightening relative to the average magnitude to further classify them. In the IC~348 field, for the variable members and probable members we found signatures of rotation in 49\% of variable members and possible members, presence of dips in 19\%, and bursts in 3\%. In the NGC~1333 field, we found 44\% consistent with rotation, 24\% from dips, and 4\% from bursts.

Spot-modulated sources exhibit 1-$\sigma$ amplitudes between 0.03 and 1.0 mag. More than 55\% have amplitudes below 0.2 mag, highlighting the sensitivity of \textit{North-PHASE} relative to earlier studies such as \citet{herbst2000variability}, where periodic stars have amplitudes $\gtrsim~0.1$~mag.

Lastly, we observed year-to-year changes in magnitude in YSOs across the \textit{North-PHASE} fields, with an example shown in Fig. \ref{fig:phase_fold}, where the object becomes brighter between the first and second year data. These longer-scale changes will be examined in more detail in future publications.


\section{Region-wide view of DISKS, ACCRETION, AND ACTIVITY}
\label{5_disks}

In this section, \textit{2MASS} and \textit{NEOWISE} infra-red photometry of both astrometric and variable members are analysed for the presence of protoplanetary disks. This is then paired with H$\alpha$ data from \textit{North-PHASE}'s \textit{J0660} filter to identify objects with ongoing accretion or activity. We then compare the H$\alpha$ excesses with the presence of disks and of rotational signatures. Finally, the diversity and completeness of disk populations from \textit{2MASS} and \textit{NEOWISE} are examined using \textit{Spitzer} mid infra-red photometry.

\subsection{Identifying disks} \label{5.1_disks}

\begin{figure*}
    \centering
    \includegraphics[width=1\linewidth]{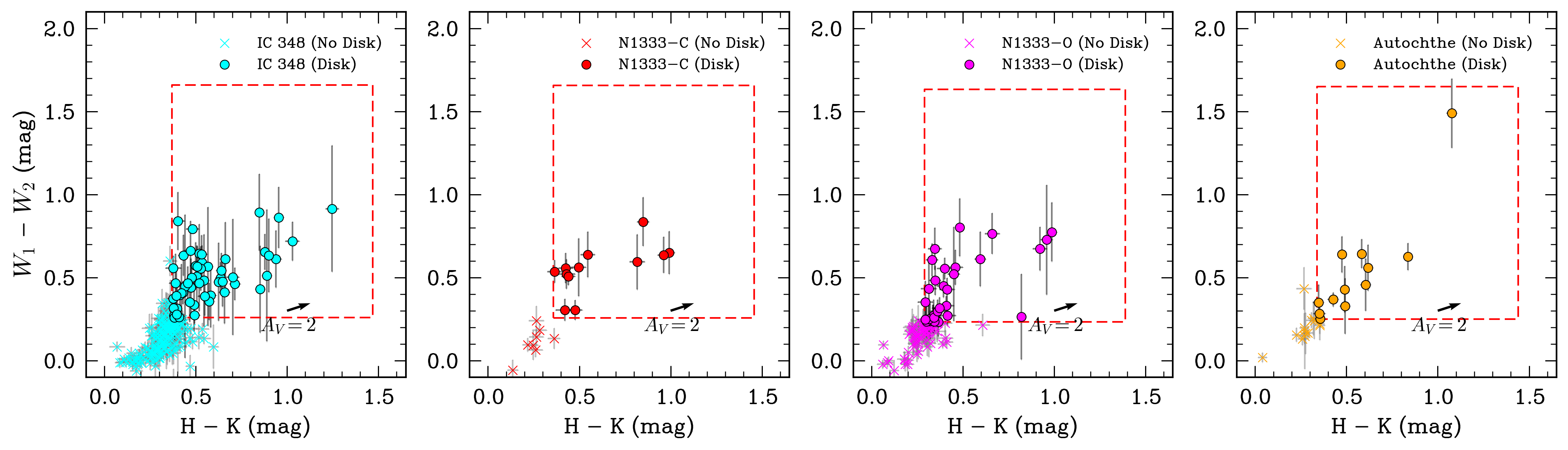}
    \caption{$W_1 - W_2$ vs.  $H-K$ diagram for the sources identified in the different subclusters. The locus of sources with IR emission consistent with protoplanetary disks is marked by the red box \citep[as per][]{ribas2014disk}, corrected for median extinction determined in Sect. \ref{3_new_members}. From top left to bottom right: IC~348 members (cyan); N1333-C (red); N1333-O (magenta); Autochthe (orange). Selection boxes have been corrected for median \textit{Gaia} DR3 extinction for their respective subcluster. An extinction vector for $A_V = 2$\,mag is shown as a black arrow on each diagram.}
    \label{fig:disks_mlm}
\end{figure*}

We examined the disk fraction of the four astrometric subclusters with infra-red photometric data, using \textit{NEOWISE} $W_1$ ($3.4\mu m$) and $W_2$ ($4.6\mu m$) bands and \textit{2MASS} $J$ ($1.3\mu m$), $H$ ($1.7\mu m$), $K$ ($2.2\mu m$) bands and a matching radius of 3" and 2" respectively. Of the 462 total objects, 401 were found to have usable infra-red photometry.
For these objects, we then plotted colour-colour diagrams involving $H-K$ against $W_1-W_2$ (Fig. \ref{fig:disks_mlm}). We considered that objects with an infra-red excess over $0.2$ mag in both colours are consistent with the presence of an inner disk \citep[as in][]{ribas2014disk}. For each subcluster we give the sources with available infra-red photometry ($N_{IR}$) with an excess ($N_{disk}$), and without $N_{no\ excess}$. The disk fraction for each group is thus given as $f_{disk}$, with corresponding $1\sigma$ binomial sampling errors, $\sigma_f=\sqrt{f(1-f)/N_{IR}}$ for each of the disk fractions. These results are in Table \ref{tab:DiskResults}, and reveal a difference between the various groups, with the disk fractions for IC~348 (21\%) and N1333-O (30\%), being lower, while N1333-C (60\%) and Autochthe (44\%) have higher fractions. When comparing the disk fraction of each subcluster with its associated colour-magnitude diagram (Fig. \ref{fig:CM_Subpops}), we observe a qualitative inverse relation between age and the presence of disks, also consistent with the age gradient in the east-west direction across the cloud \citep{wang2022distributed}, as seen on Fig. \ref{fig:PLANCK}.

\begin{figure}
    \centering
    \includegraphics[width=1\linewidth]{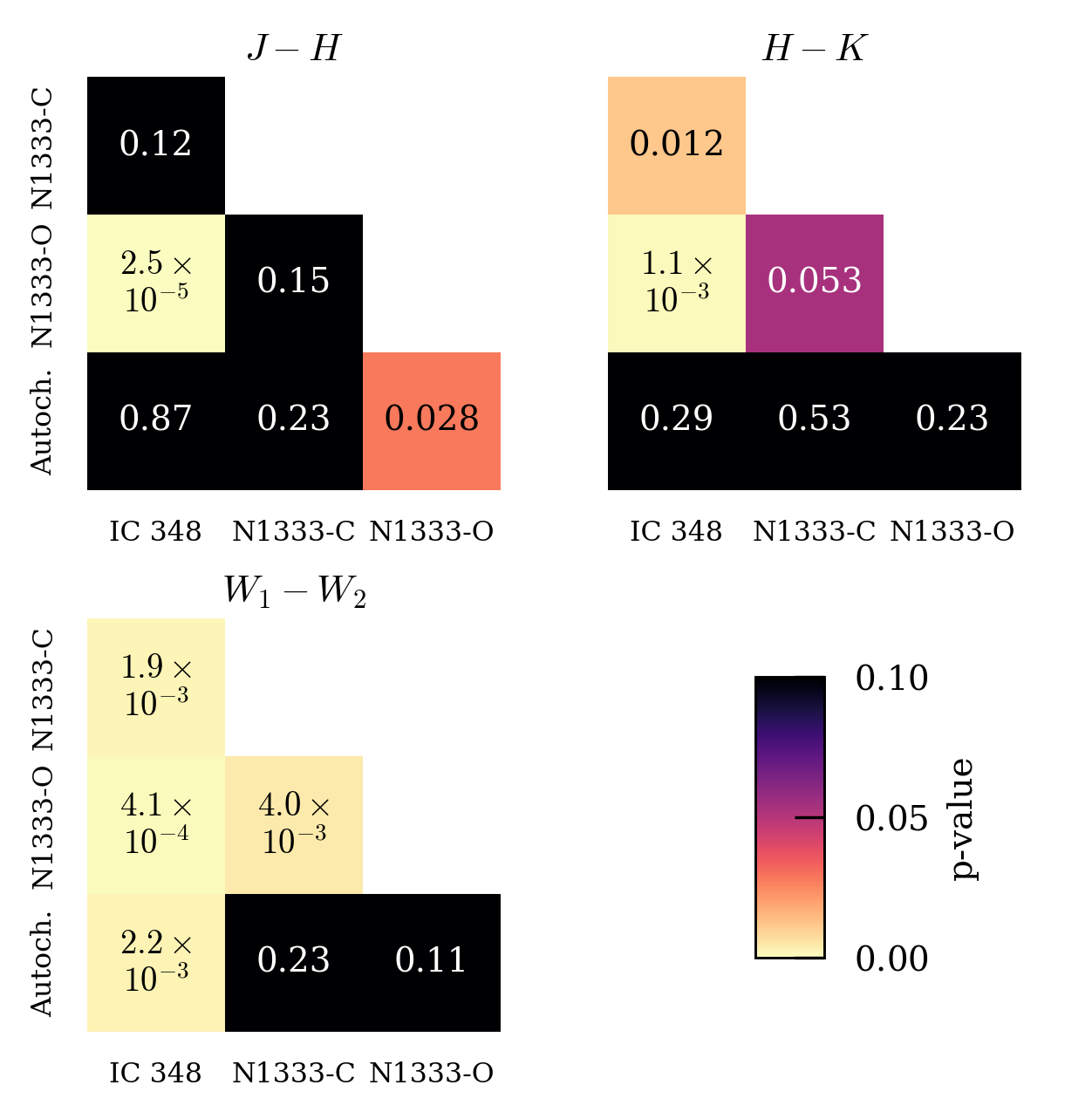}
    \caption{Diagram of the two-sampled Kolmogorov-Smirnov test \textit{p-values}, with $J-H$ (top left), $H-K$ (top right), and $W_1-W_2$ (bottom left) infra-red colours of IC~348, N1333-C and N1333-O, and Autochthe (Autoch.). The colour scale shows the significance, with smaller p-values indicated by lighter colours, and non-significant differences marked in black. These samples include all members with infra-red colours from Tab. \ref{tab:DiskResults}, corrected using median subcluster extinctions.}
    \label{fig:ks2results}
\end{figure}

Furthermore, we looked for differences between the types of disks present in each astrometric subcluster by using 2-sample Kolmogorov-Smirnov statistical tests \citep[KS2 test,][]{massey1951kolmogorov} for the IR excess of the subclusters, with the results shown in Fig. \ref{fig:ks2results}. On top of the differences in disk fraction, we found that the distribution of IC~348 excesses is significantly different from that of N1333-C in $H-K$ and $W_1-W_2$, and N1333-O in $H-K$, $J-H$ and $W_1-W_2$; while that of N1333-C significantly differs from N1333-O in $W_1-W_2$. This further highlights how these groups are distinct, in a manner independent of astrometry, with the following section further elaborating on the diversity within the disk population.

Following the same procedure than in section \ref{3.4_extinction} we obtained median $A_V=2.50$ and $1.90$~mag (with standard deviations of 1.54 and 1.74~mag) for IC~348 and NGC~1333, using \textit{Gaia} DR3 extinctions of confirmed Perseus members in their respective \textit{North-PHASE} fields. This was done irrespective of subcluster or variability classification (246 and 40 sources). These values are used to estimate disk fractions and H$\alpha$ excesses in subsequent figures. We note that the effect of minor differences in extinction is almost negligible in the IR range, although it can affect objects close to the limits, such as transition disks.

\begin{table}
\centering
\caption{IR excesses of the four astrometric subclusters and the variable member candidates in the IC~348 and NGC~1333 \textit{North-PHASE} fields. Disk candidates have both $(H-K)>0.2$~mag and $(W_1-W_2)>0.2$~mag, corrected for median extinction (Sect. \ref{3_new_members}).} 
\label{tab:DiskResults}
\begin{tabular}{@{}lrrrr@{}}
\hline
Subcluster & $N_{IR}$ & $N_{disk}$ & $N_{no\ excess}$ & $f_{disk}$ (\%) \\
\hline
IC~348    & 253 & 52 & 201 & $20.6 \pm 2.5$ \\
N1333-C   &  20 & 12 &   8 & $60 \pm 11$ \\
N1333-O   & 103 & 31 &  72 & $30.1 \pm 4.5$ \\
Autochthe &  25 & 11 &  14 & $44 \pm 10$ \\
\hline
IC~348 variables & 166 & 38 & 128 &  $22.9\pm3.3$ \\
NGC~1333 variables & 62 & 28 & 34 & $45\pm6$ \\
\end{tabular}
\end{table}

\begin{figure}
    \centering
    \includegraphics[width=0.8\linewidth]{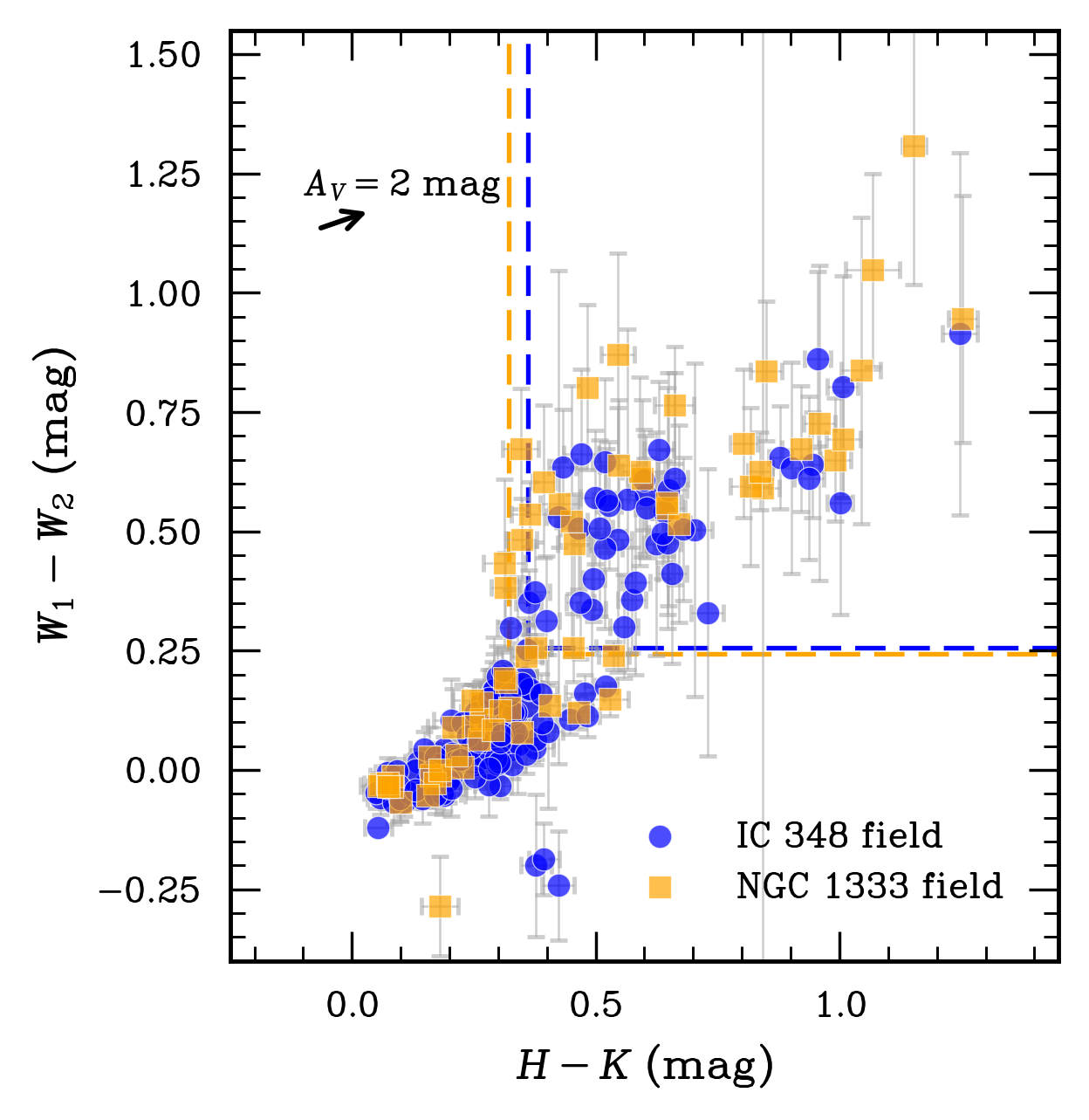}
    \caption{Infra-red excesses of members and possible members identified through variability with \textit{North-PHASE} (statistics in Table \ref{tab:DiskResults}). As in Fig.\ref{fig:disks_mlm}, the box marks the locus of sources with disks in IC~348 (blue) and NGC~1333 (orange) fields, with extinctions used described in Sect. \ref{5.1_disks}. An extinction vector of $A_V = 2$ mag shown as a black arrow. }
    \label{fig:variadisks}
\end{figure}

For the young stars that are both variable and have \textit{2MASS} and \textit{WISE} data, we found 38/166 (23\%) and 28/62 (45\%) YSOs with an infra-red excess in the IC~348 and NGC~1333 \textit{North-PHASE} fields, respectively (Fig. \ref{fig:variadisks}). However, when looking at new and probable members selected via variability, 2/40 (5$\pm$3\%) have an excess in the infra-red consistent with a disk. The difference between these fractions and those in Tab. \ref{tab:DiskResults} is possibly explained because the new objects detected by variability are outliers in proper motion, which can be a sign of them having been dynamically disturbed. Of the 50 proper motion outliers, we find that of the 35 with good-quality \textit{Gaia} DR3 data and usable infra-red data, none of them have an excess consistent with a disk. This is further discussed in Section \ref{6_discussion}.

\subsection{Accretion and activity with \textit{North-PHASE} H$\alpha$}

To detect accretion and chromospheric activity, both known to produce H$\alpha$ excess in young stellar objects \citep{whiteandbasri2003,barentsen2011}, we traced H$\alpha$ emission using the \textit{North-PHASE} J0660 narrow-band filter. We determined excess emission by comparing the observed $rSDSS$ - $J0660$ colour with the expected $rSDSS$ - $J0660$ colour derived from the calibrated PARSEC isochrone at 10 Myr (see isochrone calibration procedure and choice in Appendix \ref{z3_Calibration} and parameters in Table \ref{tab:multi_iphas_ps1_offsets}).

\begin{figure*}
    \centering
    \includegraphics[width=0.8\linewidth]{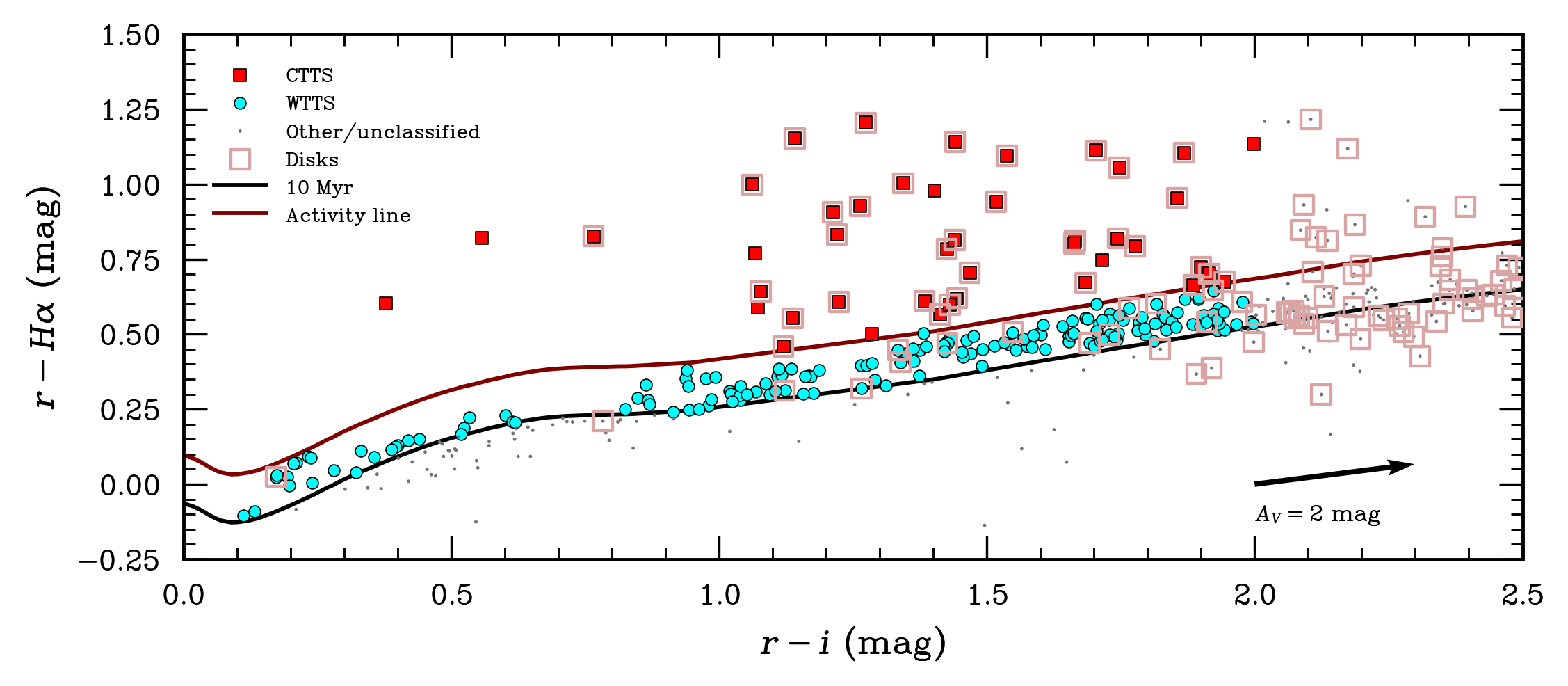}
        \caption{Colour-colour diagram displaying calibrated \textit{North-PHASE} $r-i$ vs $r-H\alpha$ ($J0660$) for the IC~348 members from this work (astrometric and variable). We include the 10 Myr isochrone (solid black), and the empirical activity line (see text) in red. Objects above the line are considered as CTTS (red squares), and active WTTS (cyan dots) appear below the line and above the 10~Myr isochrone, with the remaining cluster members as grey dots. Sources with IR excesses in WISE and 2MASS consistent with disks have an additional pink square outline. Both the 10~Myr isochrone and activity line have been corrected for extinction as in Sect. \ref{5.1_disks}. An extinction vector for $A_V = 2$\,mag is shown as a black arrow.}
    \label{fig:ha_ctts}
\end{figure*}

Since the isochrones did not account for accretion nor activity, this had to be further estimated, which we did 
using the sample of stars with spectral measurements of H$\alpha$ from the IC~348 study by \citet{herbig1998ic348}, added to by \citet{cohen2004multiyear}. This enabled us to establish an empirical separation between the H$\alpha$ excesses of \textit{Classical} and \textit{Weak-line} TTauri stars (CTTS and WTTS respectively, see Fig. \ref{fig:ha_ctts}).

Noting that the 10 Myr isochrone represented the observed distribution of objects better than younger ones, we took it as a basis. We accounted for the activity range from the existing measurements by offsetting the calibrated 10 Myr isochrone by 0.16~mag. We refer to this line as the empirical \textit{activity line}. Objects above this activity line were considered CTTS, while those between it and the 10 Myr isochrone were considered WTTS (for $r-i<2$ mag, as the objects from \citet{cohen2004multiyear} beyond that point had large errors that made the limit between CTTS and WTTS difficult to distinguish). 

In all this process, we used the deep-stacked $r$-band image as the reference for individual sources. The H$\alpha$ excesses are then defined as the vertical distance between an object and the activity line in Fig. \ref{fig:ha_ctts}. In this manner, we identify 41 sources with H$\alpha$ excess above the activity line, classified as CTTS/accretors; and 161 with H$\alpha$ between the 10 Myr isochrone and the activity line, as WTTS. 

Within the IC~348-field sample with observed $r-i<2$ and 2MASS/WISE colours, we see that of CTTS 32/34 (94\%) have an excess, compared with 12/145 (8\%) of the WTTS, and 5/56 (9\%) of the sources below the 10Myr isochrone. This is consistent with the association between accretion and inner-disk dust emission observed spectroscopically in IC~348 by \citet{dahm2008ic348}.

\begin{figure}
    \centering
    \includegraphics[width=1\linewidth]{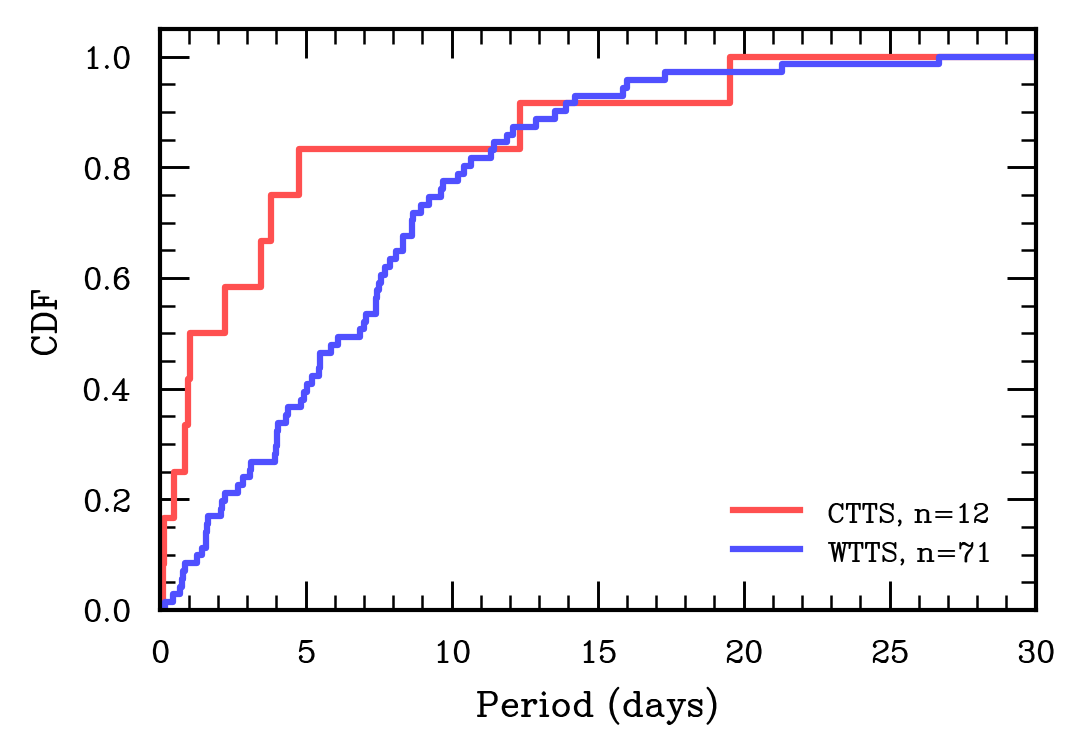}
    \caption{Cumulative density function of IC~348 periodic rotators, separated between CTTS (red) and WTTS (blue), classified using the H$\alpha$ activity in Fig. \ref{fig:ha_ctts}.}
    \label{fig:CTTS_WTTS_IC_ROT}
\end{figure}

To study the effect of accretion and the disk-star connection on rotation, we examined the rotational periods of objects with and without accretion. Following the CTTS vs WTTS classification above, the rotational periods for both types of sources are shown in Fig. \ref{fig:CTTS_WTTS_IC_ROT}. The cumulative distributions differ at both short and long periods. For the period range of $0<P\leq30$~d examined, CTTS seem to exhibit a larger proportion of rapid rotators. A two-sample Kolmogorov-Smirnov test gives $p=0.01$, providing evidence that the period distributions differ between CTTS and WTTS. These results indicate a more complex relationship than expected from simple disk-locking scenarios, further explored in Section \ref{6.3_disks}, although the difference in sizes between the CTTS and WTTS samples is noted.

The amount of IR excess can indicate differences between what types of disks we see. This is exemplified by \textit{anemic} disks with weak IR excess \citep[][identified in IC~348]{Lada2006anemic}, as well as transition and pre-transition disks, which tend to lack excess in the shorter IR wavelengths due to inner-disk gaps \citep{sicilia2008transitional,sicilia2013australis, currie2011transitional, espaillat2014transitional}. Some such objects are visible on Fig. \ref{fig:disks_mlm}, concentrated around (0.4, 0.2) in the $H-K$ vs. $W_1 - W_2$ colour-colour diagram.

To further study how disk morphology affects IR excess and its detectability in the WISE/2MASS bands that we use for the general population, we looked at the objects from our sample also found in \citet{Lada2006anemic}, using \textit{Spitzer} data from their work. Unfortunately, Spitzer did not cover the entire \textit{North-PHASE} field, but we can use the parts where there is overlap to evaluate the completeness of our disk identification with WISE. \textit{Spitzer} had a higher spatial and photometric sensitivity than WISE, being thus more effective in detecting IR colour excesses. Moreover, the combination of IRAC and MIPS bands also allowed us to infer the presence of disks with holes and gaps, where the near-IR excess from $W1$ and $W2$ may not be obvious.

\begin{figure}
    \centering
    \includegraphics[width=1\linewidth]{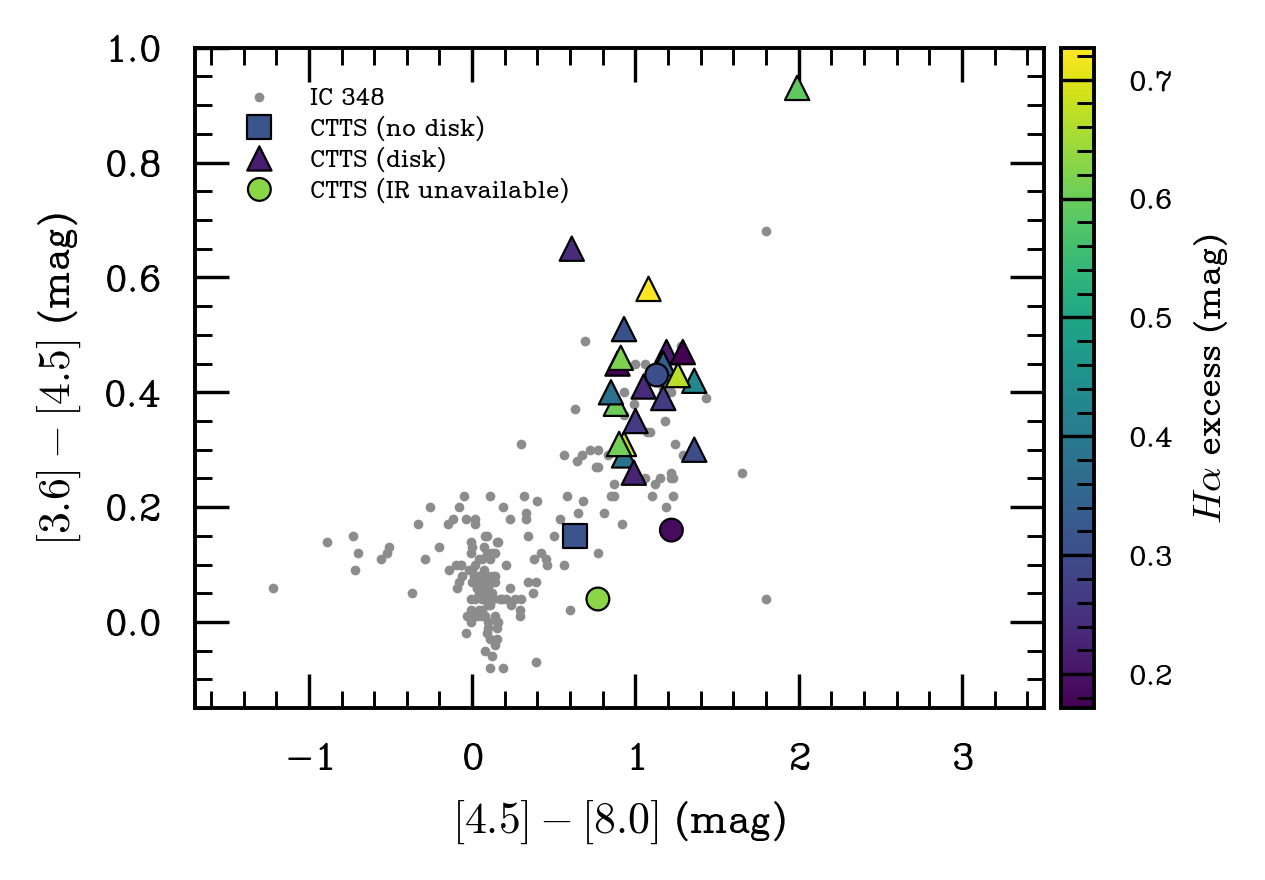}
        \caption{Colour-colour diagram displaying \textit{Spitzer} [3.6-4.5] and [4.5-8.0] colours of members of IC~348 (grey circles). IC~348 members with \textit{Spitzer} data are shown as small grey dots, with CTTS classified as in Fig. \ref{fig:ha_ctts} as having a disk (triangles) or no-disk (squares), according to Fig. \ref{fig:disks_mlm}. The colour scheme reflects the H$\alpha$ excess (side bar). \textit{Spitzer} data, being more sensitive, reveals that strong H$\alpha$ excesses are correlated with disks.}
    \label{fig:ha_ctts_spitzer}
\end{figure}

Figure \ref{fig:ha_ctts_spitzer} compares the Spitzer colours of IC~348-field members with our updated WISE/2MASS excess classification and photometric H$\alpha$ classification. Of our member sample, 74 objects have disks in the Spitzer and usable WISE/2MASS colours. Our infra-red-excess using WISE/2MASS recovers 54 of these sources (73\%). Of the 20 disks that our selection misses, 15 (75\%) are \textit{anemic}, despite them constituting only 28/74 (38\%) of the disk sample. As such, we miss 15/28 (54\%) of the anemic disks, while recovering 41/69 (89\%) of the \textit{flat/thick} population (terminology used in \citet{Lada2006anemic}).

For the CTTS in this sample (as classified in Fig. \ref{fig:ha_ctts}), 20 of 21 (95\%) have an excess consistent with a disk in WISE/2MASS, consistent with CTTS generally being accretors with a disk, as in \citet{sicilia2013tr37}. The remaining source is classified as an anemic disk in the Spitzer catalogue. This supports strong agreement between the H$\alpha$ classification and disk-related infra-red excess. Finally, across the full accepted-member overlap with usable infra-red colours, our WISE/2MASS selection misses 20/74 (27\%) of Spitzer-classified disks, 5 thick and 15 anemic disks. As such, we see that WISE/2MASS colours miss out on anemic, transitional, or more evolved disks. Future work including detailed SED fitting and a complete treatment of the stellar variability will help to clarify the relation between the presence of accretion and the properties of the underlying disk.

 \section{DISCUSSION}
\label{6_discussion}

In this section, we showcase the connection between Perseus' star-forming clusters and subclusters by first examining the kinematic and spatial structure. Then, we discuss the variability of the cluster members, along with the properties of those newly identified. Finally, we review the H$\alpha$ emission and infra-red properties that they display, and how these tie into the wider star-forming picture.

\subsection{Star-formation connection through the Perseus cloud}

\begin{figure*}
    \centering
    \includegraphics[width=0.75\linewidth]{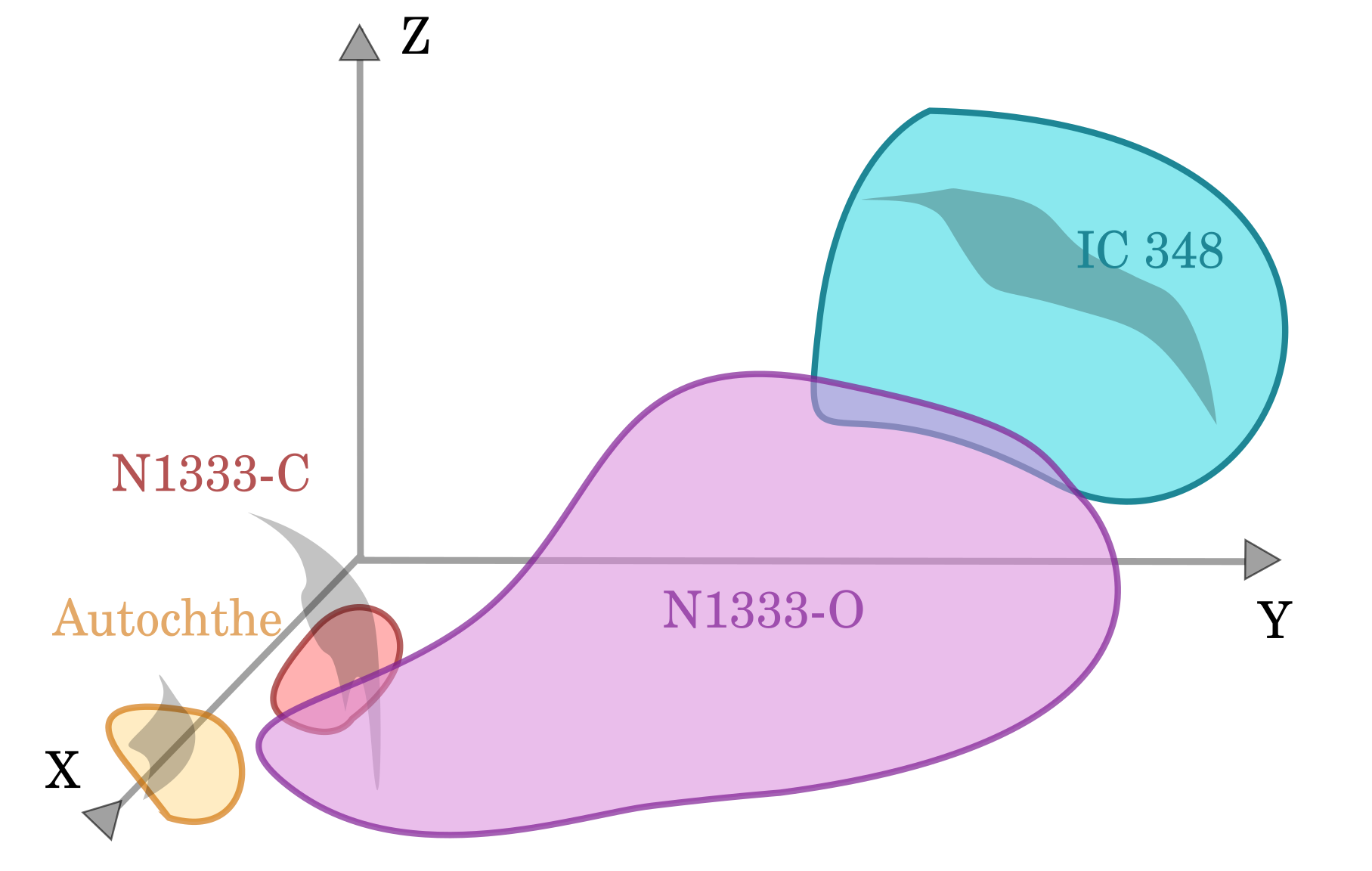}
    \caption{Sketch of the structure of Perseus discussed in this work, reprojected into the Galactic Cartesian coordinate system. The four kinematic populations are shown: IC~348 (cyan), N1333-C (red), N1333-O (magenta) and Autochthe (orange), with the densest parts of the cloud also depicted (grey) based on the \textit{Planck} 857 GHz image. We show that N1333-O overlaps in projection with both N1333-C and IC~348, although it is considerably more distant in the X-direction from IC~348. }
    \label{fig:sketch}
\end{figure*}

Our analysis reveals four distinct kinematic populations in Perseus rather than the traditional picture of two isolated clusters. We find an additional moving group that is very extended in space and thus overlaps with both clusters IC~348 and NGC~1333, while being very well defined in both parallax and proper motion. These groups are shown in Fig. \ref{fig:sketch} in 3D Cartesian coordinates to give the reader a better understanding of the region's spatial structure. 

When comparing the subclusters with those in \citet{pavlidou2021substructure}, we note that the Alcaeus population is in the same PM space as N1333-O, also seen in the IC~348 field \citep[named IC348-b in][]{froebrich2024hoys}. However, the key difference is that Alcaeus was identified as a spatially restricted group to the west of IC~348, while our astrometry-based study, which does not include information on the coordinates, allows us to discover members of N1333-O spatially extended over the entire examined field.  

This is further shown by cross-matching N1333-O with other populations identified in Perseus, which finds that of its 120 members, 36 are listed in Alcaeus by \citet{pavlidou2021substructure}. In the catalogue of \citet{olivares2023cosmic}, 54 are assigned to Alcaeus, 8 to the core of Gorgophone and 15 to its halo, with a further 30 assigned to NGC~1333. As such, 108 of the 120 N1333-O members are present in at least one of these two catalogues, but in a diverse range across distinct groups. Thus, N1333-O combines members assigned to several populations in earlier studies rather than corresponding exclusively to a single previously named group. Our analysis characterises the membership and spatial extent of this kinematically selected population. This indicates that the groups may be both part of a larger structure at $\varpi \simeq 3.4$ mas, that is spatially extended across a much larger part of Perseus than initially believed, even containing part of the two Gorgophone populations found in \citet{olivares2023cosmic} given their shared astrometric properties with N1333-O.

We also find that the Autochthe population is strongly related to both N1333 populations, presenting spatial overlap (seen in Fig. \ref{fig:PLANCK}) despite being distinct in proper motions. Additionally, the IC348 and Autochthe astrometric groups display a similarity in both proper motion in declination and parallax, despite their large spatial separation and apparent difference in age (Fig. \ref{fig:PLANCK}, \ref{fig:CM_Subpops}).

Finally, we provide the revised distances to the groups in Table \ref{Main results clusters}, with the closest of the groups being the extended population N1333-O and the farthest being IC~348. The similarity in distance of Alcaeus, Gorgophone and N1333-O, as well as their similarity in PM, suggests a sheet-like formation along the front of the cloud closest to us, also observed in the dust coverage of the region \citep{vcernis1993interstellar}. Our results also highlight the importance of an independent astrometric approach that does not rely only on the positions in the sky to avoid being limited to detecting clustering that is apparent only in projection.

The presence of a large-scale structure is further supported by a further distribution of cluster members in the extended field, where objects astrometrically associated to IC~348 were found near $\alpha=60.13^\circ$, $\delta=32.16^\circ$. Upon inspection, this population aligned with both the spatial location and proper motion space of the group denominated Electryon \citep{pavlidou2022star, Pavlidou2026ages}. Additionally, we found that IC~348's population shows a wider dispersion in coordinates compared to previous studies \citep{pavlidou2021substructure, kounkel2022dynamical, olivares2023cosmic}, further suggesting a link between the different groups in Perseus. 

Considering the complex as an individual star-forming complex, the scales are on the order of 10-20~pc, similar to those found in \citet{smilgys2017starformation}, albeit with a lower density of member objects. This difference could be explained by cluster definition, as the study by \citet{smilgys2017starformation} is biased towards spherical clusters rather than the extended and filamentary structures we found in Perseus. Nevertheless, a region such as Perseus, with very low-density clusters, is unlikely to appear spherical. In fact, the member densities found by \citet{mendigutia2022gaia} show that NGC~1333 and IC~348 are in the bottom 10\% of the clusters examined in the study, both considering objects within a 2~pc and 20~pc radius.

The large-scale structure and connection that N1333-O presents may be in line with the star-formation scenario of Perseus and Taurus being on opposite sides of a shell \citep{zucker2022localbubble}, likely caused by supernova in the region \citep[with unidentified remnants 6-22 Myr ago][]{bialy2021PerTau}. The observed proper motion outliers suggest that this could be the case, although more research is necessary to examine whether this is caused by dynamical interactions between YSOs \citep{bertini2023flybys}. In addition to the region's starkly different motion to most of the other star-forming regions found along the galactic-scale \textit{Radcliffe Wave} \citep{alves2020galactic, konietzka2024radcliffe}, we further highlight the complexity of star-formation within Perseus.

\subsection{Variability and periodicity across populations}

Variability newly identifies 80 members missed by the astrometric study, coherent with them being proper motion outliers (Fig. \ref{fig:NPMembs}). This new set of non-astrometric members, making up $\sim11\%$ (80/741) of the total membership to date, highlights the importance of techniques beyond astrometry for the complete identification of cluster members and the full characterisation of star-forming regions. The newly found young astrometric outliers display a full dynamic range from 10.8 to 19.7 magnitudes in the \textit{r}-band. We also found that these objects present a lower disk fraction when compared to the other members, suggesting a possible disruption of their disks as could be expected from dynamical interactions \citep{bate2022dust}. Their age and parallax are otherwise consistent with known cluster members, suggesting an initial common origin.

However, more work is to be done to properly track ages and stellar properties in detail, given that an age difference may also explain the differences in disk fraction. For this, a good knowledge of how the variability affects the position in the colour-magnitude diagram is essential and will be explored in future work.

As a whole, our study reveals 632 variable stars across the \textit{North-PHASE} fields, with 287 consistent with being YSOs. A significant fraction of the young variables display sinusoidal-like patterns as expected from stellar rotation in a star with spots. In particular, rotational periods are detected for 99 YSOs in IC~348 and 35 in NGC~1333. A more in-depth analysis on objects presenting different types of variability (rotationally-modulated, dippers, and bursts) and their variations over the timescales covered by \textit{North-PHASE} is reserved for future work.

These rotational periods span a range of 0.1 to $\sim$27 days (Fig. \ref{fig:rot_per_hist}), consistent with the distribution found in \citet{herbst2000variability} and \citet{cohen2004multiyear} at a period $>4$ days and $<10$ days. The primary advantage of North-PHASE is its sensitivity to both very long ($>$15 days) and short periods, including in the sub-day regime. Additionally, we see that longer periods are recovered, with $\sim$8\% of the total periodic fraction falling above 15 days and 3 beyond 30 days, with but one of the nineteen objects from \citet{herbst2000variability} seen in this range. Continuing to study these objects with long periods is one of the priorities of \textit{North-PHASE}.

\subsection{Variability across the disk evolutionary spectrum} \label{6.3_disks}

The disk fractions we derive are lower than those that have been observed before for IC~348, but similar for the core of NGC~1333 (N1333-C in this work) \citep[45 and 65\% for IC~348 and NGC~1333 respectively from][]{wang2022distributed}. However, our study now allows us to separate the various astrometric subclusters, as well as to include previously-unknown sources detected by variability.

We recover the higher disk fraction in the subclusters associated with NGC~1333, which is more pronounced in our variable sample, where half of objects present IR excess consistent with disks, despite the limitations of the WISE data. This supports the view of NGC~1333 being substantially younger. Specifically, the overlapping population N1333-O is found to have a disk fraction of $30\%$, higher than that of IC~348 while lower than NGC~1333, despite aligning with it in both PM and parallax. We note that the irregular presence of nebular material in the field can affect both the age and the derived IR excess.

In order to determine differences in the disk properties among the subclusters, we performed KS2 tests on the IR colour distributions, with the results in Fig. \ref{fig:ks2results}. Notably, IC348 and N1333-O exhibit significantly different near-infra-red colour distributions, despite having similar overall disk fractions (Table \ref{tab:DiskResults}). This difference being in the near-IR could suggest either a difference in the mass (or effective temperature) of the members of the two groups (which is not evident from the colour-magnitude diagram), or changes to the innermost disk, including the possibility of an inner disk wall. The difference between N1333-O and N1333-C appears primarily in the WISE colours, although this is subject to more scrutiny given the small sample size of 20 objects with infra-red data in N1333-C.

Looking at the relative proportion of CTTS and WTTS amongst variables, we find a lower fraction of CTTS at just 21\% (29/(29+108)) compared to 49\% for CTTS for IC~348 found in \citet{Froebrich2018HOYS}. However, this study covers a smaller area of the sky, this being the central, denser region of the cluster. Furthermore, the disk fractions for the astrometric groups found in our work are consistent with the relative ages from \citet{Pavlidou2026ages}, further highlighting the age gradient in the region. Future work on the disk structure, including the removal of variability-related effects and SED fitting, will be explored with subsequent releases of \textit{North-PHASE}.

Looking at the H$\alpha$ colour-colour diagram (Fig. \ref{fig:ha_ctts}), the objects that we classify as having disks (based on Fig. \ref{fig:disks_mlm}) mostly fall above the activity line. As mentioned above, those that fall below are expected to mostly be disks with depleted inner disk or inner holes or gaps and will be subject to further investigation, but their presence is another indication that the Perseus region presents a rich diversity in disk evolutionary stages.

Variability also reveals evidence of different rotational patterns among accreting and non-accreting stars. In particular, we find indication ($p=0.01$ in a KS2 test) that higher H$\alpha$ emitters consistent with accretion have shorter periods when compared to active stars, inconsistent with what is expected from disk locking, although only when the rotational period is \textit{under} five or six days (see Fig. \ref{fig:CTTS_WTTS_IC_ROT}). There has been much discussion in the literature regarding when and how rotational differences are seen in objects with and without accretion  \citep[e.g.][]{bouvier1993rottauri,bouvier2007magacc, sicilia2005ONCaccretion,sicilia06, cody2010orionisVar}, and the picture as it appears in recent work may be more complex than what is simply expected from disk locking \citep{froebrich26}. We note that for small samples, robustness is limited. This will be further investigated within the broader \textit{North-PHASE}. It is worth noting that our classification of CTTS and WTTS based on H$\alpha$ excesses will be re-examined as \textit{North-PHASE} monitoring continues, and the relationship is to be further explored with a larger statistical sample across \textit{North-PHASE}, including clusters with different star-formation histories and ages.

Finally, we found that of the objects classified as CTTS and WTTS based off their H$\alpha$ excess in Fig. \ref{fig:ha_ctts}, we see that 29\% and 45\% are periodic (respectively). This suggests that both CTTS and WTTS stars have a proportion of stable spots in these samples, whether they are cool or accretion driven, although WTTS are more stable. For the CTTS population, this suggests that accretion proceeds through stable columns not even disrupted by changes in the accretion rate, rather than stochastically \citep{kurosawa2013accretion}. Even if the modulation may be due to cold spots, stochastic accretion would dilute the signal and does not seem to be present. While this had been previously observed only in a minority of cases \citep{alencar2012dynamics,sicilia2015lupi,sicilia2023stable,manara2021penellope}, it is now observed for a statistically significant sample, and confirmed in other clusters from the \textit{North-PHASE} survey \citep[][Kahar et al. in prep.]{kahar2026InPrep}. This indicates that accretion columns can be stable for a substantial fraction of low-mass stars, and will be explored in further detail (including determination of stellar and spot properties) as \textit{North-PHASE} completes its 5 year Legacy.

All together, our results display that star formation across the Perseus complex cannot be described by monolithic clusters, but rather by an interconnected structure. By combining techniques, with astrometry we uncover N1333-O as a bridge linking IC~348 and NGC~1333, while variability recovers disk-depleted YSOs that would otherwise not be detected. Together with the observed progression in disk fractions and the detection of accretion, this novel combined approach provides a benchmark for how distributed star formation proceeds, demonstrating that pairing kinematics with variability is essential for reconstructing the complete evolutionary history of nearby star-forming clouds.


\section{Conclusions}
\label{7_conclusions}

We present a global analysis of the Perseus molecular cloud, finding  new young members and examining the interconnection of the two young clusters IC~348 and NGC~1333 to constrain the wider region's star formation history. Combining \textit{Gaia} DR3 astrometry with \textit{North-PHASE} multi-band photometric variability, we identify 288 new members, characterising their kinematic and spatial structures. We additionally use \textit{WISE}, \textit{2MASS}, \textit{Spitzer} infra-red and \textit{North-PHASE} H$\alpha$ photometry to diagnose circumstellar disks and signs of accretion. These results demonstrate that a multi-epoch, multi-wavelength approach pairing kinematic analysis with variability surveys is essential to recover distributed young populations that purely spatial or astrometric studies miss. The main findings are outlined below.

We resolve the Perseus population into four kinematically distinct groups: IC~348, N1333-C, N1333-O, and Autochthe, adding 211 members. Most notably, we identify N1333-O, a spatially extended population linking IC~348 and NGC~1333. This bridge population contains 120 members at $d \approx 295$~pc, including 83 additional candidates, and spans the full surveyed region while remaining highly coherent in proper motion and parallax space, suggesting that the two classical clusters of IC~348 and NGC~1333 form part of a larger connected star-forming structure.

Using \textit{North-PHASE} multi-band photometric variability, we identify 80 new members and 14 possible members in the region, outside of the region's astrometric subclusters identified with Gaia astrometry. From these, 50 are bona-fide proper motion outliers with good quality \textit{Gaia} DR3 data or sources not assigned to any of the four proper motion groups, highlighting that variability is a key technique to identify objects that are missed by astrometric surveys. Among the four astrometric YSO populations, we obtain time-resolved light curves for 323 stars, and identify 153 as variables, including stars with spots that appear as having rotationally-modulated variability, dippers, and bursters.

Members uncovered solely through variability display distinct properties relative to the kinematic sample, including a substantially lower disk fraction. In IC~348, where statistics are most robust, the disk fraction among only variability-selected sources is less than half that of the astrometric census ($5\%$ vs. $21\%$). This contrast highlights the power of multiband time-domain surveys in circumventing classic selection biases: diskless members lack characteristic infra-red excesses, while distributed or kinematically decoupled sources escape proper-motion cuts. Supported by long-term photometric stability and precise astrometry, \textit{North-PHASE} reliably isolates low-amplitude modulations, recovering the elusive diskless, non-accreting evolutionary phase.

Both disk fractions and infra-red colour distributions differ across the kinematic groups, most prominently between IC~348 and the N1333-O bridge population. This colour divergence reinforces our kinematic clustering and points to a multi-episodic star formation history across the Perseus cloud.

We present a catalogue of 99 and 35 YSO rotational periods in the IC~348 and NGC~1333 fields, with this being a large increase for what was previously known in NGC~1333. The incidence of stable periods among accreting ($29\%$) and non-accreting members ($45\%$) is somewhat lower in IC~348. This is particularly remarkable for the accreting sources, suggesting that accretion columns and associated spots are more stable than previously thought, even in the context of variable stars with variable accretion rates. 

A difference in rotational patterns among CTTS and WTTS is also observed, which may be caused by scenarios beyond disk-locking underlying both rotational and spot evolution \citep[as in][]{froebrich26}. This relationship is to be further explored using the YSOs in all \textit{North-PHASE} clusters, which will include the sources with small variability amplitudes and the potential of spot variations over time.

Together, these results show that Perseus is not a pair of isolated clusters but an interconnected star-forming complex containing multiple kinematic populations, distributed young stars, and diverse disk evolutionary pathways. Combining astrometry, variability, and multi-wavelength diagnostics reveals a substantially more complete picture of the young stellar population than any individual technique alone.


\section*{Acknowledgements}

We thank the referee, Dr. Javier Olivares, for their useful comments that helped clarify this work. E.G.M.R. is supported by the funding of the EN MN Lindsay Endowment. Given this work's use of data obtained from the T80/JAST telescope, we would like to thank the entirety of the team at the Observatorio Astrof\'isico de Javalambre (operated by the Centro de Estudios de F\'isica del Cosmos de Aragón) for scheduling and taking the observations in \textit{North-PHASE}.
We also thank The Dorne Trust for their generous support in making this research possible.
This work has used the SIMBAD database, operated at CDS, Strasbourg, France \citep{SIMBAD}, as well as Astropy \citep{astropy:2013, astropy:2018, astropy:2022} and Astroquery \citep{astroquery2019}, two community-developed Python packages intended for astronomical analysis, as well as Python \url{https://www.python.org/} to implement the code used in the project.
This work has made use of data from the European Space Agency's \textit{Gaia} mission (\url{https://www.cosmos.esa.int/gaia}), processed by the Gaia Data Processing and Analysis Consortium (DPAC, \url{https://www.cosmos.esa.int/web/gaia/dpac/consortium}). Funding for the DPAC has been provided by national institutions, in particular, the institutions participating in the Gaia Multilateral Agreement; from the Two Micron All Sky Survey, which is a joint project of the University of Massachusetts and the infra-red Processing and Analysis Center/California Institute of Technology, funded by the National Aeronautics and Space Administration and the National Science Foundation, and from the Wide-field infra-red Survey Explorer, which is a joint project of the University of California, Los Angeles, and the Jet Propulsion Laboratory/California Institute of Technology, funded by the National Aeronautics and Space Administration. This research has made use of \textit{NEOWISE} light curves \citep{mainzer2011Neowise}, data again provided by the NASA/IPAC infra-red Science Archive, which is funded by the National Aeronautics and Space Administration and operated by the California Institute of Technology.
Additionally, this work has made use of TOPCAT and STILTS \citep{taylor2005topcat, taylor2006stilts} for data exploration and catalogue creation and management. The \texttt{pyraf} software \citep{pyraf2012} employed to mask images of faulty pixels or other CCD defects, as well as \texttt{montage} \citep{jacob2010montage} to create the reference deep-stacked mosaic images. Finally, this work has also used \textit{SAO DS9} \citep{smithsonian2000DS9} for data exploration and image quality control, with the research also making use of the Aladin sky atlas, operated at CDS, Strasbourg, France.
This work was also supported by the NKFIH NKKP grant ADVANCED 149943, which has been implemented with the support provided by the Ministry of Culture and Innovation of Hungary from the National Research, Development and Innovation Fund, financed under the NKKP ADVANCED funding scheme. This work has made use of Visplot\footnote{https://www.visplot.com/.} \citep{gafton2026visplot} for scheduling the visibility of \textit{North-PHASE} targets. This research has made use of the Spanish Virtual Observatory (\url{https://svo.cab.inta-csic.es}) project funded by MCIN/AEI/10.13039/501100011033 through grant PID2023-146210NB-I00. I.M. is funded by grant PID2022-138366NA-I00, by the Spanish Ministry of Science and Innovation/State Agency of Research MCIN/AEI/10.13039/501100011033 and by the European Union.


\section*{DATA AVAILABILITY}

The \textit{North-PHASE} project is a Legacy Survey at the Javalambre
Observatory. As such, the data are released after publication in the
Javalambre Observatory site\footnote{\url{https://archive.cefca.es/}}. On the long term, the project will
contribute to the Legacy data base at Javalambre and the Spanish
Virtual Observatory, and all analysis tools, including customized
PYTHON packages, will be released to the public via GitHub by
the end of the project. In the meantime, the project team accepts
reasonable requests of data and code and is open to collaboration.



\bibliographystyle{mnras}
\bibliography{references} 



\vspace{1cm}
\appendix

\section{PHOTOMETRIC CALIBRATION}\label{z3_Calibration}

In this appendix, we discuss the specific  parameters used to obtain the calibrated magnitudes for \textit{North-PHASE} photometry, as described in Section \ref{2_membNdata}.

\subsection{Absolute Calibration}

\begin{figure}
\centering
    \includegraphics[width=1\linewidth]{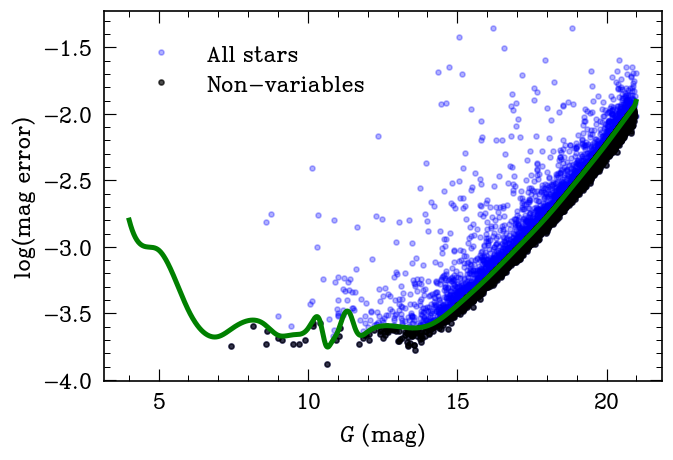}
    \caption{Identification of non-variable stars from Gaia (Gaia NVs) within the IC~348 field of \textit{North-PHASE}, using the error vs the magnitude using the $G_{Gaia}$ filter. The green line shows the average error.  The objects marked in black below the green function are those considered as \textit{Gaia NVs}.}
    \label{fig:gaianvs_ic348}
\end{figure}

As described in Sect. \ref{2_membNdata}, we selected low-variability reference sources using the magnitude-dependent distribution of $G_{Gaia}$ photometric uncertainties. These Gaia NV sources following the \textit{Gaia} DR3 documentation\footnote{Fig, 5.28, \url{https://gea.esac.esa.int/archive/documentation/GDR3/Data_processing/chap_cu5pho/cu5pho_sec_photProc/cu5pho_ssec_photVal.html}} by scaling the error in $G_{Gaia}$ by the number of good astrometric observations against magnitude. Objects below the mode were considered as non-variable, with this shown in Fig. \ref{fig:gaianvs_ic348} for the IC~348 \textit{North-PHASE} field. 

As such we found 7877 and 6992 Gaia NVs for the IC~348 and NGC~1333 \textit{North-PHASE} fields, respectively. Additionally, \textit{Gaia} DR3 BP/RP (XP) spectra for the Gaia NV sources were used to calibrate \textit{North-PHASE} photometry, cross-matched with a radius of 1". This resulted in 1055 and 954 Gaia NVs with \textit{Gaia} XP spectra in the IC~348 and NGC~1333 fields, respectively. 

 Table \ref{tab:linear} shows the parameters for the absolute calibration explained in Section \ref{2_membNdata} (for $m_{x,cal} = A + Bm_x$, where instrumental magnitude in filter $x$ is $m_x$).

\begin{table}
	\centering
	\caption{Summary of the absolute calibrations for the \textit{North-PHASE} filters for both IC~348 and NGC~1333. The calibration followed a $m_{x,cal} = A + Bm_x$ fit. Here we give the $A$ and $B$ coefficients, the R$^2$, the Mean Absolute Deviation (MAD) and Root Mean Square (RMS) of the fit for each filter. The number of stars used to derive the calibration is also given. The calibration across both clusters is similar, although not exactly the same.}
	\label{tab:linear}
	\begin{tabular}{lcccccc}
		\hline
		Filter & A ($A$) & B ($B$) & $R^2$ & MAD & RMS & $N_{\mathrm{stars}}$ \\
		\hline
		\multicolumn{7}{c}{\textbf{IC~348}} \\
		\hline
		$g_{\mathrm{SDSS}}$ & -22.32 & 2.54 & 1.00 & 0.05 & 0.09 & 1051 \\
		$r_{\mathrm{SDSS}}$ & -21.91 & 2.52 & 1.00 & 0.02 & 0.07 & 1051 \\
		$i_{\mathrm{SDSS}}$ & -22.10 & 2.51 & 1.00 & 0.03 & 0.06 & 1050 \\
		$z_{\mathrm{SDSS}}$ & -22.48 & 2.50 & 1.00 & 0.02 & 0.05 & 1054 \\
		$J0660$             & -24.50 & 2.52 & 1.00 & 0.03 & 0.05 & 1051 \\
		\hline
		\multicolumn{7}{c}{\textbf{NGC~1333}} \\
		\hline
		$g_{\mathrm{SDSS}}$ & -22.66 & 2.56 & 1.00 & 0.05 & 0.08 & 951 \\
		$r_{\mathrm{SDSS}}$ & -22.68 & 2.57 & 1.00 & 0.03 & 0.08 & 951 \\
		$i_{\mathrm{SDSS}}$ & -22.73 & 2.55 & 1.00 & 0.03 & 0.06 & 951 \\
		$z_{\mathrm{SDSS}}$ & -23.15 & 2.54 & 1.00 & 0.03 & 0.07 & 951 \\
		$J0660$             & -25.46 & 2.58 & 0.99 & 0.04 & 0.09 & 948 \\
		\hline
	\end{tabular}
\end{table}

\subsection{Calibration of the isochrones for the OAJ filters}
\label{z3_call_isos}

In this work, we use the PARSEC evolutionary tracks of various photometric systems to obtain stellar properties such as mass, age and activity (IMF from \citealt{kroupa2001variation, kroupa2002initial}; extinction from \citealt{cardelli1989relationship,odonnell1994rnu}; and \citealt{bressan2012tracks, chen2014parsec, chen2015massive, tang2014parsec, marigo2017parsecColibri, pastorelli2019parsec, pastorelli2020parsec})\footnotemark. We generated synthetic photometry from \textit{GaiaXP} spectra for \textit{IPHAS} filters, fitting it to the synthetic photometry for the \textit{OAJ} filters, and obtained the relationship between the systems. The resulting fit parameters indicated a simple magnitude offset to be the best option.

\footnotetext{From the \textit{CMD 3.9} webpage, provided by the Osservatorio Astronomico di Padova at \url{https://stev.oapd.inaf.it/cgi-bin/cmd}.}

Then, to transform from a photometric system to another, we corrected the PARSEC isochrones using
\begin{equation*}
        m_{x, corr}^{iso} = m^{iso}_x + \Delta m_x.
\end{equation*}
where $m^{iso}_x$ are the isochrone magnitudes, $\Delta m_x$ is the offset between the photometric systems, and $m_{x, corr}^{iso}$ is the corrected value, for filter $m_x$.
For determining H$\alpha$ excess in our objects we use the isochrones sampled for \textit{IPHAS} filters, with the resulting offsets between filter systems shown in Table \ref{tab:multi_iphas_ps1_offsets}

\begin{table}
    \centering
    \caption{Results of the isochrone calibration, showing the
    linear offset between the \textit{IPHAS} and \textit{North-PHASE} derived using synthetic photometry on 2008 Gaia NVs from IC~348 and NGC~1333.
    }
    \label{tab:multi_iphas_ps1_offsets}
    \begin{tabular}{lccc}
        \hline 
        Filter (NP) & Filter & Offset & STD \\
        \hline

        rSDSS &   r &  0.116 & 0.008  \\
        iSDSS &   i &  0.402 & 0.009  \\
        J0660 (H$\alpha$)  &  H$\alpha$ &  0.304 & 0.055   \\
        \hline
    \end{tabular}
\end{table}

As a final note, we used the 10 Myr isochrone instead of others for ages closer to the nominal age of the clusters because we found that they had a tendency to underestimate the $r-J0660$ colours observed. In addition, the activity line was created by shifting this 10~Myr isochrone by a value that could reproduce the separation between CTTS and WTTS \citep{cohen2004multiyear}.

\subsection{NEOWISE data usage}

\begin{figure}
\begin{tabular}{cc}
  \includegraphics[width=\linewidth]{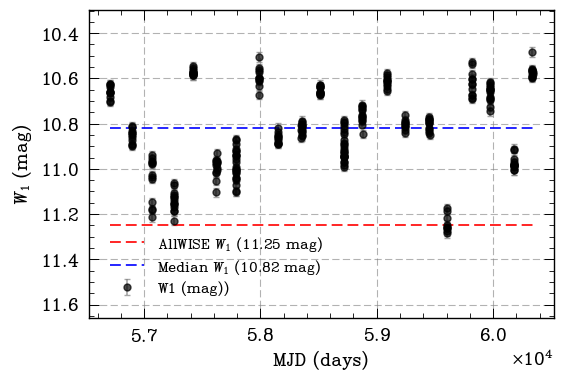} \\
   \includegraphics[width=\linewidth]{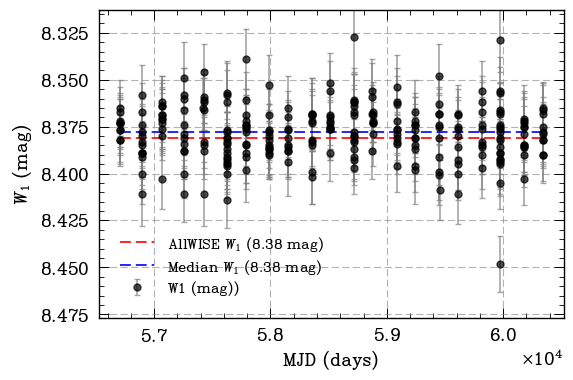} \\

\end{tabular}
\caption{Examples of two objects for which the WISE magnitudes are not representative of the overall behaviour (compared to \textit{NEOWISE}, top) vs others where they are (bottom). In black, we display the \textit{NEOWISE} light curve for the $W_1$ filter. The blue dashed line shows the median value, and the red dashed line shows the \textit{AllWISE} value. The coordinates of the two sources are RA: 56.4131931, Dec: 32.440019 and RA: 56.3454346, Dec: 32.6411209, given for identification.}
\label{fig:neowiselcs}
\end{figure}

\begin{figure}
    \centering
    \includegraphics[width=0.9\linewidth]{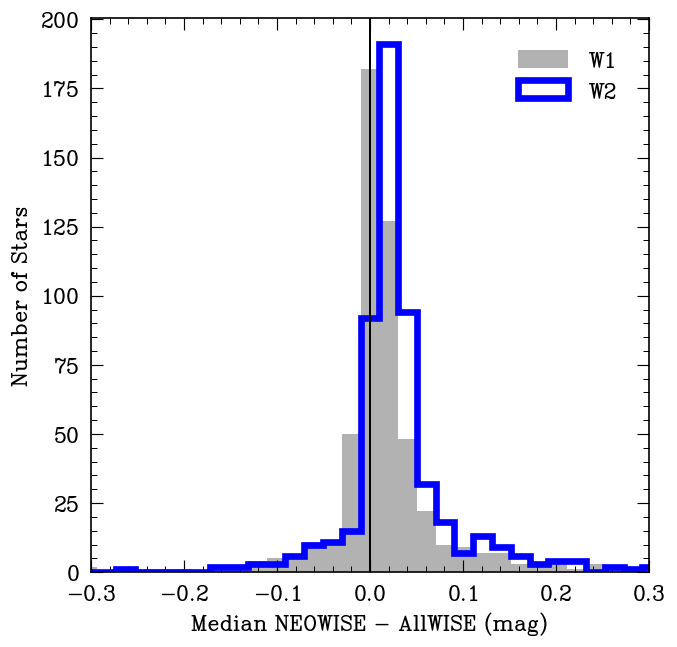}
    \caption{Distribution of differences between median \textit{NEOWISE} and \textit{AllWISE} values for the 587 objects in the sample of YSOs, for $W_1$ (grey filled), and $W_2$ (blue line). The plot is zoomed in to (-0,3, 0.3) mag, and we include a vertical black line at zero, which helps display the asymmetry in the distributions. }
    \label{fig:neowise_dist}
\end{figure}

In Section \ref{5_disks}, the infra-red excesses of objects were calculated using \textit{NEOWISE} light curves, with two examples shown in Fig. \ref{fig:neowiselcs}. \textit{NEOWISE} was used instead of the standard \textit{AllWISE} magnitudes because we observed that 78/587 (13\%) of sources had a difference of $>0.1$ mag between the median \textit{NEOWISE} and \textit{AllWISE} in $W_1$, with 76/587 (13\%) in $W_2$. We also include the distribution of deviations between the median \textit{NEOWISE} and \textit{AllWISE} values for the sample in Fig. \ref{fig:neowise_dist}, where it is evident that there is an asymmetry in the distributions. We note that this could be due to the population of IC~348 containing a large proportion of optically variable sources from Section \ref{3.5-Analysis}.

\section{MEMBERS AND PHOTOMETRIC PROPERTIES}
\label{z1_members}

\subsection{Member Tables}\label{ap:members_astrometry}

In this section, we include the list of members and provide further information regarding their status and their origin (e.g. astrometry vs variability). Table \ref{tab:known_members} shows the sample containing 1238 objects in Perseus, with 701 of these being members, and 40 being possible members of IC~348, NGC~1333 and Autochthe. We classify the membership of sources as described in Sect. \ref{sec:revisiting_membership} for both astrometric and variable members, with the two visually excluded CMD sources marked as rejected (see Fig, \ref{fig:new_variables_cmd}). For the sources used in this study, Table \ref{tab:known_members} provides source IDs, coordinates and reference epoch, astrometric membership status, subcluster, variability status, variable membership status and whether it is a new member. The meaning of these is described in the figure caption.

The \textit{North-PHASE} periods for these objects are presented in Table \ref{tab:periods_table}. These contain periods for both members (113) and probable members (21), and include three objects with $P>30d$. The full table is available online\footnote{\url{https://archive.cefca.es/catalogues/north_phase-paper2}.}.

\begin{table*}
\centering

\caption{Catalogue of 1238 sources in the Perseus region. Coordinates are ICRS at reference epoch $J2016$. Astrometric and variable membership (M$_{ast}$ and M$_{var}$) gives the Gaia classification from Sect. \ref{sec:revisiting_membership}: M, member; PM, probable member; PN, probable non-member; R, rejected; U, no Gaia parallax. Subcluster (Subcl.) gives the assigned kinematic group (a dash means unassigned). Variable (Var.) is \textit{Y} for sources in the cleaned North-PHASE variable selection and \textit{N} otherwise, while  \textit{New} shows \textit{Y} for a newly identified member or candidate, \textit{N} for a previously known member or candidate, and a dash for sources not retained in the archived combined sample. The reference column contains the first recorded literature ADS bibcode, or \textit{'this work'} for new candidates without an earlier reference. The full table is available electronically.}
\label{tab:known_members}
\begin{tabular}{lrrllllll}
\hline
Source ID & RA & Dec. & M$_{ast}$ & Subcl. & Var. & M$_{var}$ & New & Reference  \\
 & (deg) & (deg) & & & & & & (first) \\
\hline
Gaia DR3 121031873459621248 & 51.918842 & 31.260876 & M & - & Y & M & Y & This work \\
2MASS J03283695+3123121 & 52.153979 & 31.386643 & PM & - & Y & P & N & 1976AJ.....81..958V \\
2MASS J03290313+3122381 & 52.263097 & 31.377202 & PN & - & Y & PN & N & 1983AJ.....88.1040H \\
Gaia DR3 121031839099883008 & 51.917436 & 31.259832 & M & - & Y & R & - & - \\
EM* LkHA  270 & 52.323649 & 31.379137 & U & - & Y & U & N & 1962AdA\&A...1...47H \\
Gaia DR3 123910081367783552 & 50.786750 & 30.807294 & M & - & N & - & N & 2021MNRAS.503.3232P \\
Gaia DR3 124834465705955584 & 52.013857 & 32.844585 & M & IC348 & N & - & Y & This work \\
Gaia DR3 124034399197073024 & 51.926990 & 31.285441 & M & N1333-C & Y & M & N & 2018A\&A...618A..93C \\
Gaia DR3 124715993327422208 & 51.117620 & 32.426207 & M & N1333-O & N & - & Y & This work \\
Gaia DR2 123967049813899008 & 50.852595 & 31.051426 & M & Autochthe & N & - & N & 2021MNRAS.503.3232P \\
... & ... & ... & ... & ... & ... & ... & ... & ... \\
\hline
\end{tabular}
\end{table*}

\begin{table}
\centering
\caption{Examples from the rotational-period catalogue for members and probable members within $2.2<\varpi<4.1$ mas. The error given is the standard deviation of the periods from different bands, detailed in Section \ref{4.2variaperio}. These include three periods longer than 30 days, and six periods shorter than 0.3 days, both flagged by a colon. We additionally include the \textit{North-PHASE} field containing the source, either IC~348 or NGC~1333. Finally, a tag is included to detail dips (d), bursts (b), visually noisy light curves (x), or objects with no tag (-) alongside rotation.}
\label{tab:periods_table}
\begin{tabular}{rrrll}
\hline
RA & Dec. & Period & Field & Tags \\
(deg) & (deg) & (days) & & \\
\hline

55.953223 & 32.125890 & 40.520: $\pm$ 0.097 & IC~348 & - \\
55.288102 & 31.743831 & 11.453 $\pm$ 0.094 & IC~348 & d \\
56.101215 & 32.172059 & 14.214 $\pm$ 0.020 & IC~348 & bx \\
55.637207 & 31.705671 & 26.694 $\pm$ 0.078 & IC~348 & x \\
55.156700 & 32.497446 & 1.278 $\pm$ 0.000 & IC~348 & - \\
52.441733 & 31.077453 & 0.122: $\pm$ 0.000 & NGC~1333 & x \\
52.213340 & 31.331852 & 8.183 $\pm$ 0.006 & NGC~1333 & d \\
52.266112 & 31.363481 & 2.084 $\pm$ 0.021 & NGC~1333 & x \\
51.926990 & 31.285441 & 9.659 $\pm$ 0.007 & NGC~1333 & - \\
... & ... & ... & ... & ... \\
\hline
\end{tabular}
\end{table}

\subsection{Variability}\label{ap:members_variability}

The Stetson index $S_{a-b}$ \citep{Stetson1996indices}, calculated for pair of filters $a$ and $b$, is obtained by the equation
\begin{equation}
    S_{a-b} = \frac{1}{\sqrt{N(N-1)}} \sum^N_{i=0}sign(P(a-b)_i\sqrt{|P(a-b)_i|},
\end{equation}
where 
\begin{equation}
    P(a-b)_i = \frac{m_{a,i} - \overline{m}_{a}}{\sigma_{a,i}}  \frac{m_{b,i} - \overline{m}_{b}}{\sigma_{b,i}}.
\end{equation}
Here, $N$ is the number of observation pairs, and $m_{x,i}$ is the $i$-th magnitude, $\sigma_{x,i}$ is its uncertainty, and $\overline{m}_{x}$ is the average magnitude and of filter $x$, where x can be a or b. The filter pairs used were $g-r$, $g-i$, $g-z$, $r-i$, $r-z$ and $i-z$. The uncertainty used is the standard deviation of each set of 3 measurements on a given night.

The second variability index used in this work \citep{SiciliaAguilar2004CepOB2Index, sicilia2024north} referred to as \textit{SA04}, which quantifies the fraction of data points that are above an uncertainty threshold for a given magnitude. The version used in \textit{North-PHASE} is modified to additionally account for objects that have large-scale variations on a small amount of nights, allowing us to probe for flaring behaviour and improves detection of low-amplitude variations. To calculate the typical uncertainty as a function of magnitude for filter $x$, $\sigma_x(m_x)$, the magnitudes are grouped into $15$ bins, The average is calculated for each bin, with a spline interpolation used as  $\sigma_x(m_x)$. The deviation for the magnitude on night $i$ in filter $a$ is 
\begin{equation}
    \Delta_{a,i} = \frac{|m_{a,i} - \overline{m}_a|}{\sqrt{2}\sigma_{fit, a, i}(m_{a,i})},
\end{equation}
with $\overline{m}_a$ as the uncertainty for the star, and $\sigma_{fit, a, i}$ giving the expected uncertainty for the $i$'th night, in filter $a$, at magnitude $m_{a,i}$. The $\sqrt{2}$ factor is to normalise the deviation when calculating the full index for the object, calculated for filter $a$ as
\begin{equation}
    SA04_a = \frac{1}{N-1}\sum^N_{i=0}erf(\Delta_{a,i}).
\end{equation}

This was done for the $g$, $r$, $i$, $z$ and $J0660$ filters. It is worth noting that the index has some magnitude dependency due to low counts in the brighter bins in IC~348 and NGC~1333, due to a sparse field, reducing the reliability of detection in bright objects. However, this is compensated by the dual use of Stetson and SA04 indices.

\begin{figure}
    \centering
    \includegraphics[width=0.8\linewidth]{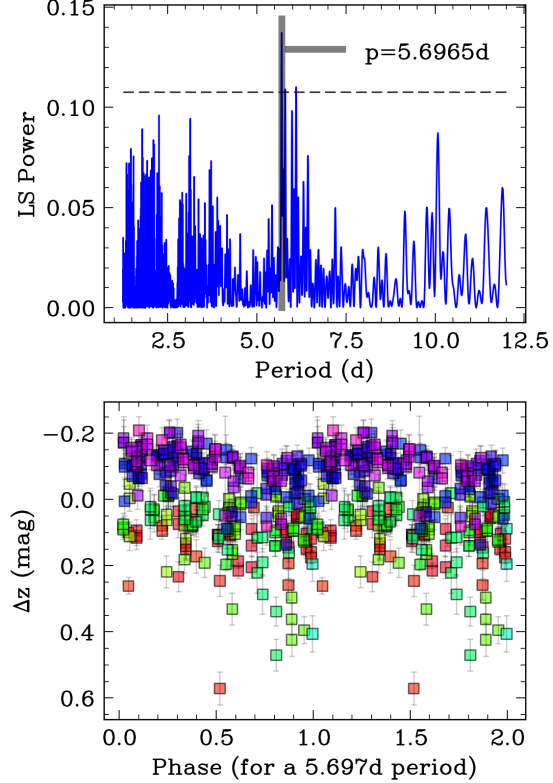}
    \caption{Example of a \textit{North-PHASE} periodogram (top), alongside the phase-folded light curve at the encountered period (bottom). The colour scheme maps observation epoch (earliest being red, latest being purple). Long-term variations are observed as we see that there is a net brightening of the object between the first year (red, green) and second year of data (blue, purple). This object is a YSO at RA = 55.494, Dec. = 31.825, in the IC~348 field.}
    \label{fig:phase_fold}
\end{figure}

\subsection{Photometric exclusions}

\begin{figure}
    \centering
    \includegraphics[width=1\linewidth]{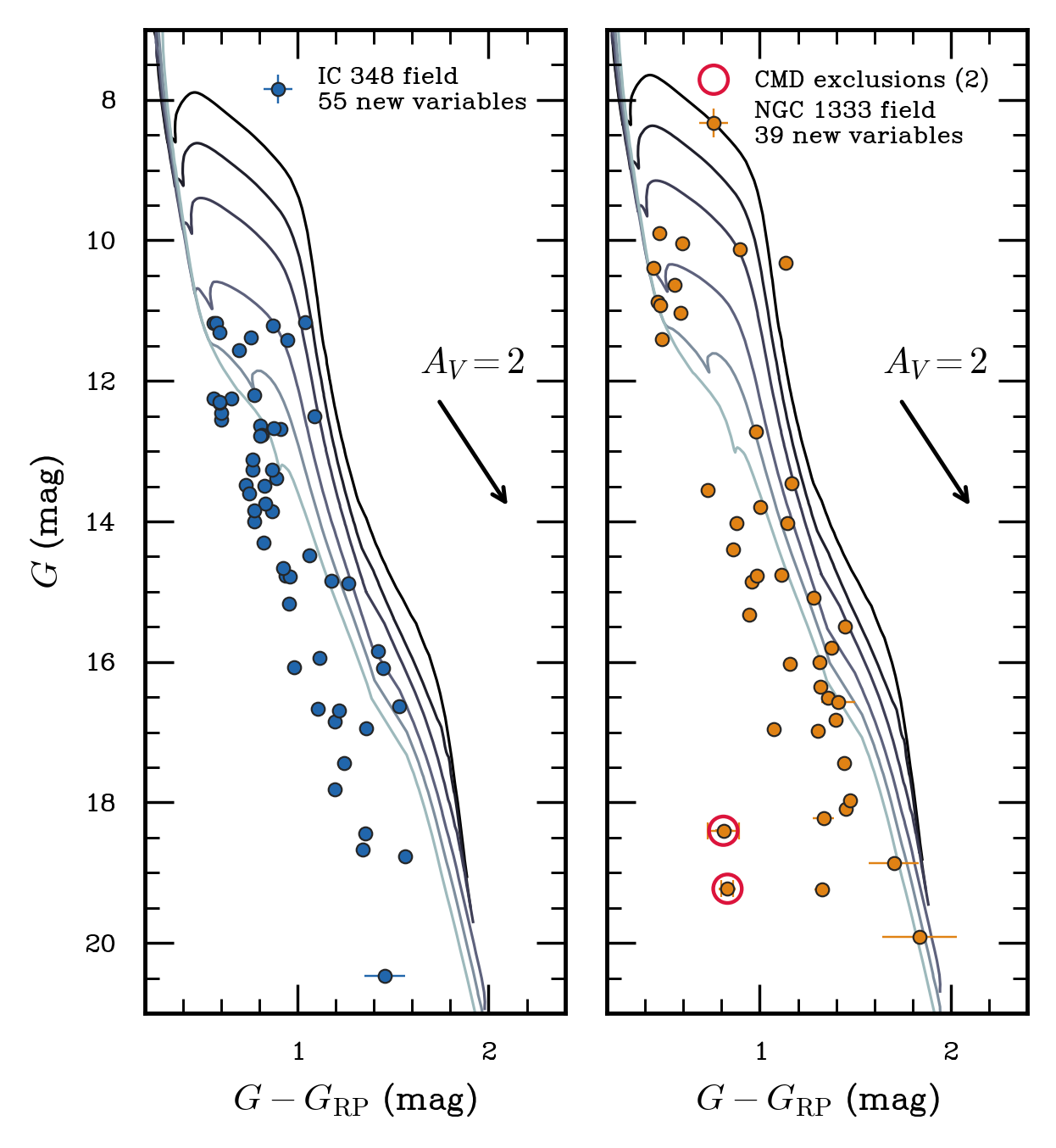}
    \caption{CMDs of the 96 new variable candidates  (\textit{G} vs. \textit{$G-G_{RP}$} for the IC~348 (left) and NGC~1333 (right) \textit{North-PHASE} fields (see labels). The two NGC~1333-field sources with $G>18$ and $G-G_{RP}<1$ are excluded (red circles). The PARSEC isochrones are shown as lines (from darkest to lightest: 0.5, 1, 2, 5, 10 and 20 Myr), corrected by the median extinction from \textit{Gaia} of the IC~348 and N1333-C group. An extinction vector of $A_V = 2$ mag shown as a black arrow.}
\label{fig:new_variables_cmd}

    \label{ap:fig:cmd_variables}
\end{figure}

In Sect. \ref{3.5-Analysis}, we described the removal of two new variable objects from the NGC~1333 \textit{North-PHASE field} using a CMD. The CMDs are shown in Fig. \ref{ap:fig:cmd_variables}, with the sources being inconsistent with the rest of the objects, at $G-G_{RP}<1$~mag, at $G\simeq18.4$ and $19.2$~mag. As such, they were manually excluded from the membership, but remain in the catalogue, flagged as photometric outliers.

\vspace{1cm}


\section{MLM and Mahalanobis selection metrics}\label{z2_MLM}

In this appendix, we present the Maximum Likelihood Method following \citet{roccatagliata20203d}. Then, we show the results table of the small-field contamination test in Tab. \ref{tab:control_fields}, and finally, the confusion matrix from which we obtain the accuracy and F1 scores given in Sect. \ref{3_new_members}.

\subsection{Maximum Likelihood Method}

For each subcluster $j$, defined by $a_j$ $=$ [$\varpi_j$, $\mu_{\alpha_j}$, $\mu_{\delta_j}$], $\sigma_j$ $=$ [$\sigma_{\varpi_j}$, $\sigma_{\mu_{\alpha_j}}$, $\sigma_{\mu_{\delta_j}}$] and its share of the region's total members $f_{Sj}$, the likelihood function of the $i$-th star for the $j$-th population is established as

\begin{equation}
    L_{i,j} = (2\pi)^{-3/2}|C_{i,j}|^{-1/2}\times exp\left[ -\frac{1}{2}(a_i-a_j)'C^{-1}_{i,j}(a_i-a_j) \right],
\end{equation}

where $C_{i,j}$ is the covariance matrix and $|C_{i,j}|$ its determinant, with $(a_i-a_j)'$ as the transpose of the vector

\begin{align}
    a_i - a_j &= \begin{bmatrix}
           \varpi_i - \varpi_j \\
           \mu_{\alpha_i} - \mu_{\alpha_j} \\
           \mu_{\delta_i} - \mu_{\delta_j} \\
         \end{bmatrix}.
\end{align}

The correlation between astrometric uncertainties is accounted for by the covariance matrix $C_{i,j}$ \citep{lindegren2000astrometric}, paired with the subcluster standard deviations. It is given by
\begin{align}
    C_{i,j} &= \left[ \begin{smallmatrix}
            \sigma_{\varpi_i}^2 + \sigma_{\varpi_j}^2 & \sigma_{\varpi_i} \cdot \sigma_{\mu_{\alpha_i}} \cdot \rho_i(\varpi,\mu_{\alpha}) & \sigma_{\varpi_i} \cdot \sigma_{\mu_{\delta_i}} \cdot \rho_i(\varpi,\mu_{\delta}) \\
            \sigma_{\varpi_i} \cdot \sigma_{\mu_{\alpha_i}} \cdot \rho_i(\varpi,\mu_{\alpha}) & \sigma_{\mu_{\alpha_i}}^2 + \sigma_{\mu_{\alpha_j}}^2 & \sigma_{\mu_{\alpha_i}} \cdot \sigma_{\mu_{\delta_i}} \cdot \rho_i(\mu_{\alpha},\mu_{\delta}) \\
            \sigma_{\varpi_i} \cdot \sigma_{\mu_{\delta_i}} \cdot \rho_i(\varpi,\mu_{\delta}) & \sigma_{\mu_{\alpha_i}} \cdot \sigma_{\mu_{\delta_i}} \cdot \rho_i(\mu_{\alpha},\mu_{\delta}) & \sigma_{\mu_{\delta_i}}^2 + \sigma_{\mu_{\delta_j}}^2 \\
         \end{smallmatrix}\right],
\end{align}

where $\rho_i(\varpi,\mu_{\delta})$, $\rho_i(\varpi,\mu_{\alpha})$, and $\rho_i(\mu_{\alpha},\mu_{\delta})$ are the non-diagonal elements of the covariance matrix, made available by \textit{Gaia}. Then, we compute the total likelihood for the $i$-th star with

\begin{equation}
    L_i = \sum_{j=1}^{n} f_{Sj} L_{i,j},
\end{equation}

where $n$ is the number of different subclusters. Finally, the probability for the $i$th star to be in subcluster $j$ is thus
\begin{equation} \label{probMaha}
    P_{i,j} = f_{Sj} \frac{L_{i,j}}{L_i}.
\end{equation}

\subsection{Validation of new member selection}

Here we present the full results of the small-field contamination test in Tab. \ref{tab:control_fields}. We see that for three fields there are no contaminants, with the fourth discussed in Sect. \ref{6_discussion}.

\begin{table}
\centering
\caption{Results for the four control fields of $0.2^\circ$ radius. The field objects are filtered in the same way as the target sample. Contaminants satisfy the Mahalanobis-distance and membership-score criteria, with the only two selected assigned to IC~348, further discussed in Sec. \ref{6_discussion}.}
\label{tab:control_fields}
\begin{tabular}{ccrrr}
\hline
RA & Dec. & All & Filtered & Selected \\
(deg) & (deg) & & & \\
\hline
56.13 & 28.16 & 1434 & 21 & 0 \\
60.13 & 32.16 & 2190 & 30 & 2 \\
48.30 & 31.33 & 1149 & 24 & 0 \\
52.30 & 27.31 & 1079 & 12 & 0 \\
\hline
\multicolumn{2}{l}{Total} & 5852 & 87 & 2 \\
\hline
\end{tabular}
\end{table}

The confusion matrix and other quality metrics given  in Sect. \ref{3_new_members} were obtained with the following method. First, we generated synthetic parallaxes and proper motions for each object for each subcluster using a normal distribution with average, standard deviation and corresponding $N_{mem}$ from Tab. \ref{Main results clusters}. Due to the correlation between the astrometric Gaia parameters (positions, astrometry and photometry), these are difficult to accurately simulate. As such, we retained the uncertainties and covariance values of the original $N_{mem}$ for each subcluster. These sources were then combined with an observational comparison sample from a field of $2^{\circ}$ radius used as a background, centred on RA = $6^{h}40^{m}52.10^{s}$, Dec. = $+9^{\circ}52'36.98"$, creating synthetic test field to which the Mahalanobis distance was applied. The same 80\% threshold used for membership was applied. As such, the evaluated sample contained 250 synthetic members and 2198 comparison-field sources; with one of the synthetic members removed by the quality cuts. This choice of error and covariance determination, and observational background is in line with the scope of this largely observational study.

\begin{figure}
    \centering
    \includegraphics[width=0.8\linewidth]{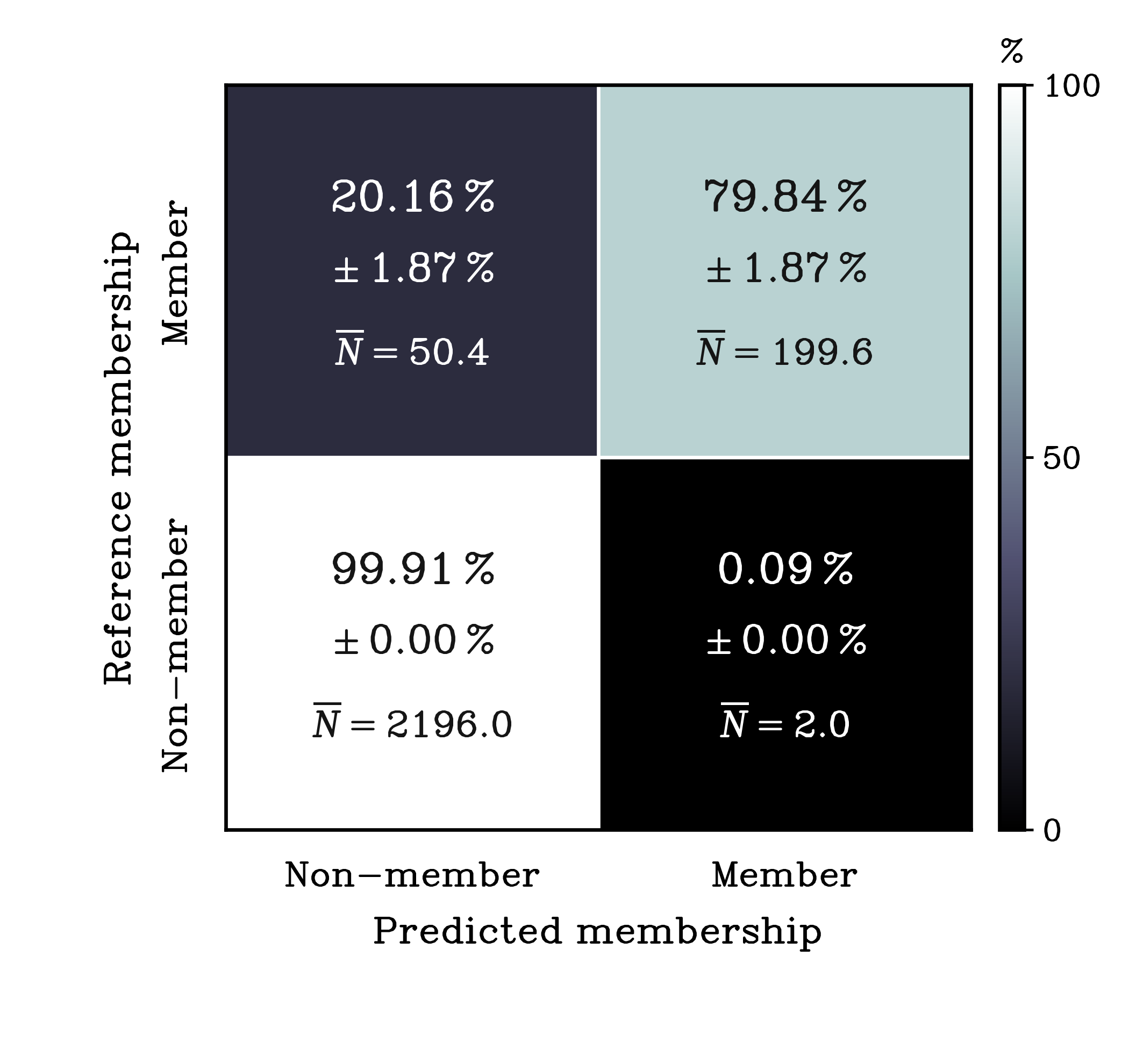}
    \caption{Mean confusion matrix from the ten synthetic member recovery tests run on the $2^\circ$ radius comparison-field. The upper row shows synthetic members that were rejected on the left (false negatives), and recovered on the right (true positives). The lower row shows comparison-field sources that were rejected on the left (true negatives, left), with those selected as members on the right (false positives). Percentages are normalised across each row, for each reference class, shown by cell colours. Annotations give the mean percentages and their sample standard deviations across realisations, together with the mean counts, $\overline{N}$}.
    \label{fig:mlm_confusion}
\end{figure}

As a note, after including the additional Mahalanobis-selected candidates, the observed sample contained 461 members and 2926 field sources, giving a ratio of $1:6.35$, lower compared to the comparison-field's ratio of $1:8.79$. The samples therefore have comparable make-ups. This experiment was repeated ten times with independent synthetic astrometry generations, with the averaged confusion matrix displayed in Fig. \ref{fig:mlm_confusion}.

\begin{table}
\centering
\caption{Performance metrics of the test using synthetic members and reference background, averaged across the ten runs. The errors provided are the standard deviations of the values across the ten runs, expressed in percentages.}
\label{tab:synthetic_performance}
\begin{tabular}{lc}
\hline
Metric & Mean $\pm$ standard deviation (\%) \\
\hline
Precision         & $99.01 \pm 0.02$ \\
Recall            & $79.84 \pm 1.87$ \\
$F_1$ score       & $88.39 \pm 1.15$ \\
Accuracy          & $97.86 \pm 0.19$ \\
Balanced accuracy & $89.87 \pm 0.93$ \\
False-positive rate & $0.091 \pm 0.000$ \\
False-negative rate & $20.16 \pm 1.87$ \\
\hline
\end{tabular}
\end{table}

With these results, and taking membership as the positive class, the type~I error rate is the false-positive rate ($\mathrm{FP}/(\mathrm{FP}+\mathrm{TN})$) at $0.09 \pm 0.00\%$ , and the type~II error rate is the false-negative rate ($\mathrm{FN}/(\mathrm{FN}+\mathrm{TP})$) at $20.16 \pm 1.87\%$. The full table of metrics is shown in Tab. \ref{tab:synthetic_performance}.


\vspace{1cm}


\bsp	
\label{lastpage}
\end{document}